\documentclass[fleqn,usenatbib]{mnras}

\usepackage{newtxtext,newtxmath}

\usepackage[T1]{fontenc}

\DeclareRobustCommand{\VAN}[3]{#2}
\let\VANthebibliography\thebibliography
\def\thebibliography{\DeclareRobustCommand{\VAN}[3]{##3}\VANthebibliography}

\usepackage{graphicx}	
\usepackage{amsmath}	

\usepackage{hyperref}
\usepackage{url}
\usepackage{booktabs}
\usepackage{multirow}
\usepackage{xcolor}

\title[Detailed Spectral Study of EP240904a]{A Detailed Spectral Study of the Black Hole X-ray Binary Candidate EP
J182730.0-095633 with EP and NICER: The Additional Soft Component and Accretion Geometry}

\author[Ye \& Shi]{
ZhiMin Ye,$^{1}$
ChangSheng Shi,$^{1}$\thanks{E-mail: shics@hainanu.edu.cn}
\\
$^{1}$School of Physics and Optoelectronic Engineering, Hainan University, Haikou 570228, China\\
}

\date{Accepted XXX. Received YYY; in original form ZZZ}

\pubyear{2026}

\begin{document}
\label{firstpage}
\pagerange{\pageref{firstpage}--\pageref{lastpage}}
\maketitle

\begin{abstract}
We analyse selected \textit{Einstein Probe} (EP) and \textit{Neutron Star Interior Composition Explorer} (NICER) observations of the black hole X-ray binary candidate EP J182730.0-095633 during its September 2024 outburst. The source shows no clear state transition over the interval considered here and remains dominated by a hard power-law continuum. Of the 20 spectra analysed, 9 show statistically significant additional spectral structure beyond an absorbed power law. Joint fits sharing hydrogen column density constrain disc parameters in nearly all observations, agreeing with the two well-constrained individual fits. The excess can be represented by a multicolour disc blackbody, although alternative phenomenological descriptions, such as a single-temperature blackbody, are also statistically acceptable. Under a standard thin-disc interpretation, low-spin (\(a_*\sim0\)) and low-inclination (\(i\sim15^\circ\)) solutions place the inferred inner radius inside the innermost stable circular orbit (ISCO) across the Galactic stellar-mass parameter space, whereas \(a_*\sim0.998\) and \(i\sim75^\circ\) solutions permit the disc to extend to just outside the ISCO. Such a compact disc geometry is difficult to reconcile with the reported \(\sim0.04\) Hz quasi-periodic oscillation if it traces Lense--Thirring precession of an extended hot flow. A compact re-condensed inner disc offers a possible alternative. In this simplified framework, \(a_*\sim0.998\) and \(i\sim75^\circ\) solutions permit stellar-mass black holes at \(\sim1\)--25 kpc and inner-disc accretion rates as low as \(\dot M_{\text{in}}\sim10^{-3}~\dot{M}_{\text{Edd}}\), consistent with the faint outburst.
\end{abstract}




\section{Introduction}
X-ray binaries (XRBs), in which a compact object accretes matter from a stellar companion, provide natural laboratories for accretion physics in strong gravity. In black hole X-ray binaries (BHXRBs), outbursts are usually attributed to thermal-viscous instabilities triggered by mass accumulation in the disc \citep{lasota2001,hameury2020}. These outbursts are often accompanied by spectral state transitions \citep{remillard2006,belloni2010}, which trace a characteristic `q'-shaped track in the hardness-intensity diagram (HID). In the hard state, the X-ray spectrum is dominated by a power-law component with a high-energy cutoff \citep{esin1997,done2007}, generally associated with inverse Compton scattering in a hot corona. In the soft state, thermal emission from a standard accretion disc \citep{S&S1973, kubota1998, abramowicz1988, sadowski2011} becomes dominant as the inner disc extends close to the ISCO (\citealp{bardeen1972}).

However, not all BHXRB outbursts undergo the canonical hard-to-soft state transition. In some outbursts, the source remains in the hard state throughout its evolution, a phenomenon commonly referred to as a hard-only outburst \citep{tetarenko2016, alabarta2021}. The physical origin of these outbursts remains poorly understood. Although the thermal-viscous disc instability can account for the triggering of an outburst, it does not by itself explain why some outbursts undergo a state transition while others remain in the hard state. Understanding hard-only outbursts is therefore important for establishing the physical conditions governing spectral state transitions and the evolution of the accretion geometry in BHXRBs.

Hard-only outbursts are commonly associated with a truncated accretion disc and a hot inner flow, because evaporation can prevent the thin disc from reaching the ISCO at low accretion rates \citep{MMH1994,liu2005}. Their spectra therefore remain dominated by hard Comptonized emission \citep{done1999}. Advection-dominated accretion flow (ADAF) and luminous hot accretion flow (LHAF) models describe such hot flow regimes over a broad luminosity range \citep{narayan&yi1994,yuan2004,yuanHotAccretionFlows2014a}. However, the dominance of hard Comptonized emission does not necessarily imply the absence of optically thick material close to the black hole. Establishing whether such material can survive or form during a hard-only outburst is important for understanding the interplay between the hot and cold accretion phases.

\begin{table*}
    \centering
    \renewcommand{\arraystretch}{1.1}
    \caption{Summary of the X-ray observations used in this work. The EP/FXT and NICER observations are sorted chronologically. Each observation is assigned a label consisting of the mission name and the day of observation in September 2024 (UTC). For multiple observations by the same mission on the same day, Roman numerals (I, II) are appended in chronological order.}
    \begin{tabular}{cccccc}
    \toprule
    Mission & ObsID & Label & Start Time (UTC) & End Time (UTC) & Exposure (s)\\
    \midrule
    EP    & 06800000074 & EP-240906       & 2024-09-06T10:23:39 & 2024-09-06T12:49:50 & 5965.70\\
    NICER & 7204880101  & NICER-240907    & 2024-09-07T14:39:32 & 2024-09-07T22:28:29 & 223.00\\
    EP    & 06800000081 & EP-240907       & 2024-09-07T16:51:26 & 2024-09-07T17:41:25 & 2983.11\\
    NICER & 7204880102  & NICER-240908    & 2024-09-07T23:59:06 & 2024-09-08T23:27:51 & 3661.00\\
    EP    & 06800000079 & EP-240908I      & 2024-09-08T12:06:15 & 2024-09-08T14:32:00 & 5941.23\\
    EP    & 06800000080 & EP-240908II     & 2024-09-08T20:06:48 & 2024-09-08T22:33:00 & 3934.81\\
    NICER & 7204880103  & NICER-240909    & 2024-09-09T03:54:54 & 2024-09-09T10:18:26 & 1369.00\\
    EP    & 06800000082 & EP-240909I      & 2024-09-09T13:44:59 & 2024-09-09T14:34:59 & 2984.13\\
    EP    & 06800000083 & EP-240909II     & 2024-09-09T21:45:58 & 2024-09-10T00:12:11 & 2716.18\\
    EP    & 06800000087 & EP-240910I      & 2024-09-10T05:46:58 & 2024-09-10T08:10:21 & 5318.74\\
    EP    & 06800000088 & EP-240910II     & 2024-09-10T20:12:45 & 2024-09-10T21:02:47 & 1580.08\\
    EP    & 06800000089 & EP-240911I      & 2024-09-11T05:49:57 & 2024-09-11T08:13:42 & 5360.77\\
    EP    & 06800000090 & EP-240911II     & 2024-09-11T20:15:45 & 2024-09-11T21:05:48 & 1499.80\\
    NICER & 7204880105  & NICER-240912    & 2024-09-12T03:14:21 & 2024-09-12T06:23:48 & 399.00\\
    EP    & 06800000091 & EP-240912       & 2024-09-12T04:16:46 & 2024-09-12T08:17:05 & 7580.71\\
    EP    & 06800000095 & EP-240913I      & 2024-09-13T07:32:11 & 2024-09-13T09:58:27 & 5885.73\\
    EP    & 06800000096 & EP-240913II     & 2024-09-13T13:57:00 & 2024-09-13T16:23:16 & 5976.25\\
    EP    & 06800000097 & EP-240914       & 2024-09-14T12:23:50 & 2024-09-14T14:50:08 & 5977.73\\
    EP    & 06800000098 & EP-240915       & 2024-09-15T12:26:54 & 2024-09-15T14:21:27 & 4090.99\\
    EP    & 06800000110 & EP-240917       & 2024-09-17T07:44:28 & 2024-09-17T08:34:37 & 2992.12\\
    \bottomrule
\end{tabular}
    \label{tab:data_log}
\end{table*}

In disc-corona evaporation and condensation
models, part of the hot flow can re-condense close to the black hole and
form a weak inner cool disc. The resulting composite geometry contains a
truncated outer disc, an intervening hot flow, and a compact inner disc
\citep{liu2007, Taam2008, liu2011}. Such a condensation-fed disc can
coexist with a dominant hot corona or ADAF in the low/hard state and still
produce detectable soft X-ray thermal emission.

Observational evidence for inner optically thick structures has also been reported. Weak thermal disc components with fitted inner-disc temperatures \(kT_{\rm in}\sim0.2-0.4\) keV have been detected in the low/hard states of GX 339-4 \citep{Miller2006, tomsick2008} and Swift J1753.5-0127 \citep{miller&H&M2006}. Both have been interpreted as possible signatures of cool disc material at relatively small radii. During low/hard-state spectral softening in Swift J1753.5-0127, the fitted disc temperature increased from about \(0.2\) to \(0.45\) keV, while the 0.01–10 keV thermal-disc flux \(F_{\rm disk}\) did not follow the \(F_{\rm disk}\propto T_{\rm in}^{4}\) relation expected for a constant inner radius \citep{yoshikawa2015}. Similarly, MAXI J1348-630 showed an unusually hot disc component with a small apparent radius during the rising hard state, which \citet{Zhang2022} associated with gradual condensation of the hot, optically thin accretion flow.

EP J182730.0-095633 (namely EP240904a) provides an opportunity to test whether such a composite geometry is relevant to a faint hard-only outburst. The source was first detected by the Wide-field X-ray Telescope (WXT) on board the \textit{Einstein Probe} (EP) mission on 2024 September 4 \citep{chengAtel2024}. Previous observations suggested a faint, hard-only X-ray outburst, with spectra that can be described by a simple absorbed power-law model \citep{Cheng2025}. Follow-up observations with the Nordic Optical Telescope (NOT) failed to identify an optical counterpart \citep{fuAtel2024}, suggesting that the system is either heavily obscured or intrinsically faint.

However, the publicly available outburst data have not yet been used to search systematically for additional spectral structure. In particular, establishing whether a weak thermal component can coexist with dominant Comptonized emission during this hard-only outburst may provide important constraints on the physical conditions under which an accretion flow remains in the hard state. Such a search can also test whether the observations favour a conventional truncated-disc geometry or permit a composite geometry containing a compact inner cool disc. We therefore analyse the public EP/FXT and NICER observations, test whether the spectra require components beyond the dominant power law, and examine the accretion geometries allowed by the spectral constraints. We then delimit the model-dependent parameter space in black hole mass, spin, inclination, and distance.

\begin{figure*}
    \centering
    \includegraphics[width=0.98\textwidth]{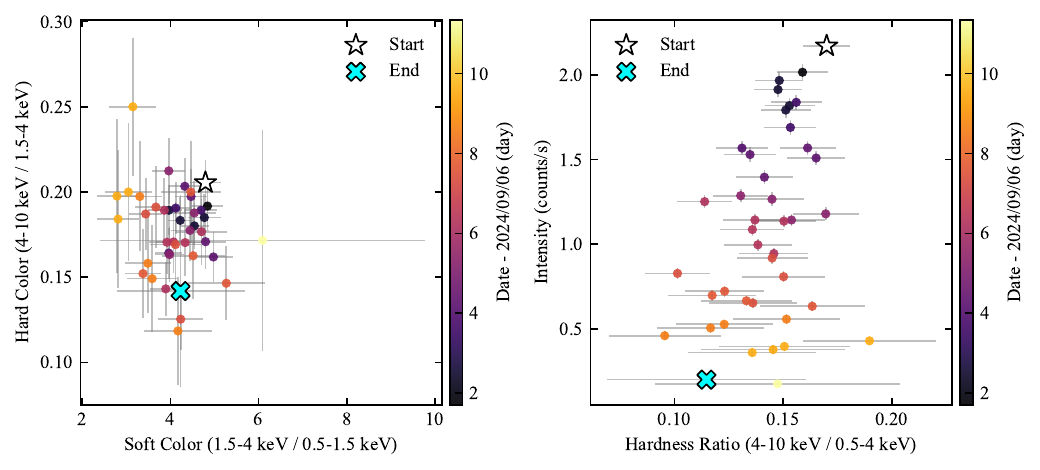}
    \caption{The colour-colour diagram (left) and hardness-intensity diagram (right) of EP J182730.0$-$095633 based on EP/FXT Timing Mode data. The data points are colour-coded by time, expressed as days since 2024 September 6, with the `Start' (white star) and `End' (cyan cross) markers indicating the temporal evolution. In the CCD, the soft colour is defined as the ratio of the count rate in the 1.5--4.0~keV band to that in the 0.5--1.5~keV band, and the hard colour is the ratio of 4.0--10.0~keV to 1.5--4.0~keV. In the HID, the hardness ratio is defined as the count rate ratio between 4.0--10.0~keV and 0.5--4.0~keV, while the intensity represents the total count rate in the 0.5--10.0~keV range. Error bars represent the $1\sigma$ statistical uncertainties propagated from the original light curve data.}
    \label{fig:ccd_hid}
\end{figure*}

\section{Observations and data reduction}
Following the WXT discovery, the Follow-up X-ray Telescope (FXT) on board EP responded promptly and initiated a monitoring campaign. During the subsequent month, several X-ray missions, including the \textit{Hard X-ray Modulation Telescope} (Insight-HXMT; \citealp{zhangOverviewHardXray2020}), NICER \citep{Gendreau2016}, the \textit{Nuclear Spectroscopic Telescope Array} (NuSTAR; \citealp{harrison2013}), and \textit{Swift}, performed intermittent observations. Here we analyse the early EP/FXT and NICER observations.

\subsection{EP}
EP is a mission dedicated to time-domain and high-energy astrophysics. Its payload comprises the WXT for all-sky monitoring and the FXT for detailed observations of transient and eruptive sources. The FXT is characterised by several key performance specifications, including a broad energy band of 0.5--10.0~keV and an effective area exceeding 100~cm$^2$ at 1.25~keV.

EP/FXT repeatedly monitored the source from 2024 September 6 to September 24. After September 17, the source count rate declined to the background level, so only the September 6--17 data are used for our analysis. Although EP/WXT first detected the source on September 4, those data are not publicly available and are therefore not included here.

The EP/FXT data were reduced using \texttt{FXTDAS v1.30} together with \texttt{CALDB v1.30}. Following the FXT User Guide v1.30, we ran the \texttt{fxtchain} task and defined source and background extraction regions to generate the final light curves and spectra. For the full frame (FF) mode, the source spectra were extracted from annular regions with inner and outer radii of \(15''\) and \(80''\), respectively, to mitigate pile-up effects. For the partial window (PW) mode, circular source regions with a radius of \(80''\) were adopted, while circular background regions with a radius of \(120''\) were used for both the FF and PW modes. For the timing mode (TM), \(3'\times1'\) rectangular regions were used for both the source and background extraction. All background products were extracted from nearby source-free regions.

\subsection{NICER}
NICER performed four intermittent observations between 2024 September 7 and September 12, all of which were used for the spectral analysis. Data reduction was conducted using \texttt{NICERDAS v14} and \texttt{CALDB v20240206}. Following the official guidelines\footnote{\url{https://heasarc.gsfc.nasa.gov/docs/nicer/nicer_analysis.html}}, we used the \texttt{nicerl2} and \texttt{nicerl3} tasks to generate the final scientific products. To estimate both the geophysical and cosmic X-ray backgrounds, we adopted the \texttt{SCORPEON} model. Table~\ref{tab:data_log} provides a detailed log of all observations used in this work.

\section{Data analysis and results}
\subsection{Hardness–intensity diagram and spectral state evolution}
A detailed timing analysis of this outburst has already been presented by \citet{Cheng2025}; here we use the EP/FXT TM data only to construct the colour-colour diagram (CCD) and hardness-intensity diagram (HID) and to characterise the state evolution.

We extracted light curves in three energy bands: soft (S: 0.5--1.5 keV), medium (M: 1.5--4.0 keV), and hard (H: 4.0--10.0 keV). These bands correspond to Pulse Invariant channels 73--215, 215--472, and 472--925, respectively, where PI is a gain-corrected instrumental scale linearly mapped to energy. To reduce statistical noise, the data were rebinned with an integration time of 1024 s per point. These products were used to generate the CCD and HID shown in Fig.~\ref{fig:ccd_hid}, using a custom \texttt{Python v3.12} script with the \texttt{Astropy v6.1.3} package \citep{astropy:2013, astropy:2018, astropy:2022}.

Fig.~\ref{fig:ccd_hid} illustrates the spectral state evolution during the monitored part of the outburst. The HID shows an approximately order-of-magnitude decline in intensity within 12 d, consistent with \citet{Cheng2025}, whereas the hardness ratio changes only weakly. The CCD points vary stochastically within a narrow range. Together, these behaviours indicate that no significant spectral state transition occurred during the observed interval. The increased late-time scatter is likely dominated by the decreasing signal-to-noise ratio at lower fluxes.

\subsection{Spectral fitting and evolution of the parameters}
Spectral analysis was performed using \texttt{XSPEC v12.15.0d}. The EP/FXT spectra were analysed over 0.5--10.0 keV, while the NICER spectra were fitted over 0.22--15.0 keV to better constrain the \texttt{SCORPEON} background model. During the initial data analysis, we identified emission line features around 0.5--1.0~keV in the NICER-240908 spectrum. To account for these features, we considered the neutral oxygen K$\alpha$ line and the solar wind charge exchange
(SWCX) emission lines (O\,VII and O\,VIII) \citep{snowden2004,balman2024}. Following the recommendations in the NICER documentation\footnote{\url{https://heasarc.gsfc.nasa.gov/docs/nicer/analysis_threads/scorpeon-overview/}}, we allowed the normalisations of these lines, which are
fixed at zero by default in the \texttt{SCORPEON} background
model, to vary where necessary. Relevant \texttt{SCORPEON} parameters were allowed to vary when permitted by the data and were included as nuisance parameters in the MCMC sampling. Source-component fluxes quoted below were calculated over 0.5--10.0 keV for consistency with the EP/FXT analysis. 

The EP/FXT spectra were rebinned with \texttt{grppha v3.1.0} to a minimum of 25 counts per bin, and $\chi^2$ statistics were adopted for their spectral fitting. For the NICER spectra, we instead employed the C-statistic, which preserves the Poisson likelihood and provides more robust constraints on the \texttt{SCORPEON} background parameters. For joint fits involving both instruments, we applied the \texttt{gain} command in XSPEC to the EP/FXT spectra to account for potential uncertainties in the energy calibration of the newly commissioned instrument. We adopted the \texttt{WILM} solar abundances \citep{Wilms_2000} and the \texttt{VERN} photoelectric cross sections \citep{Verner1996}. Unless otherwise stated, each fit was followed by MCMC sampling with the default XSPEC Gaussian proposal, using chain lengths of $1.28\times10^{6}$ and $2.56\times10^{6}$ for the individual and joint fits, respectively. The $90\%$ credible intervals were derived from the chains.

\begin{figure*}
    \centering
    \includegraphics[width=0.98\textwidth]{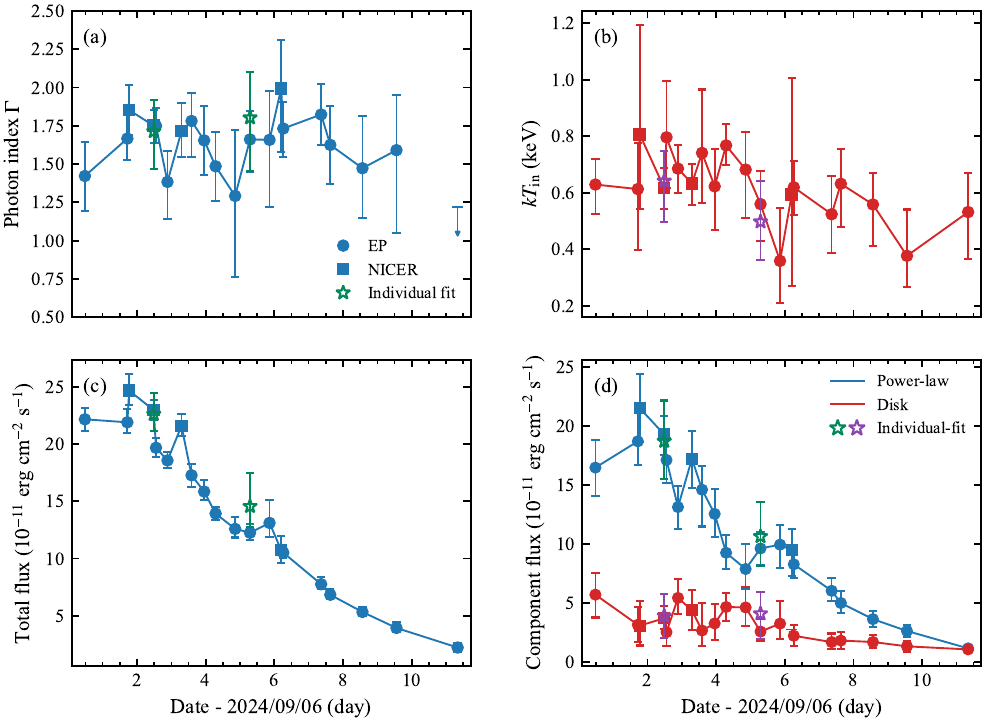}
    \caption{Evolution of \(\Gamma\), \(kT_{\text{in}}\), total 0.5--10 keV flux, and component fluxes from the joint spectral fits. Circles and squares denote EP and NICER observations, respectively. Blue and red indicate the power-law and \texttt{diskbb} components. Open green and purple stars indicate the individual fitting results for NICER-240908 and EP-240911I, respectively. Error bars indicate 90\% credible intervals, and downward arrows mark 90\% upper limits for observations in which the corresponding parameters are poorly constrained.}
    \label{fig:spectral_parameter_evolution}
\end{figure*}

We adopted an absorbed power-law as the baseline model. Although \citet{Cheng2025} previously fitted these observations, we repeated the analysis with updated reduction software and calibration files, which can affect derived EP spectral parameters.

We defined the model as \texttt{TBabs*cflux*powerlaw}, with the power-law normalisation fixed at unity. The initial values were \(N_{\rm H}=3.0\times10^{22}\,\mathrm{cm^{-2}}\) for the equivalent hydrogen column density and \(\Gamma=2\) for the power-law photon index, based on \citet{Cheng2025}. All spectra can be described to first order by the absorbed power-law model, and the posterior distributions are physically plausible. The fit statistics nevertheless indicate that some observations may require additional spectral structure. These fits were performed independently for each spectrum, and the fitting results are presented in the individual fitting section of Table~\ref{tab:powerlaw_and_diskbb_spectral_fits}.

We then tested for an optically thick disc-like component, as commonly expected when a hot central corona coexists with accretion-disc emission in BHXRBs \citep{makishima1986}. We first used \texttt{TBabs*(powerlaw+diskbb)}. Because the thermal component is weak, the disc temperature and normalisation can become strongly degenerate. We therefore reformulated the model as \texttt{TBabs*(cflux*powerlaw+cflux*diskbb)} and fixed both additive component normalisations at unity, replacing them with the corresponding component fluxes.

The fits were initialised with \(N_{\rm H}=3.0\times10^{22}\,\mathrm{cm^{-2}}\), \(\Gamma=2\), and \(kT_{\rm in}=0.5~\mathrm{keV}\). In most observations, the weak disc component is strongly degenerate with the power-law continuum, so the two components cannot be constrained simultaneously. By contrast, NICER-240908 and EP-240911I yield well-constrained source-parameter posteriors and allow reliable two-component fits. For the remaining observations, we derived \(90\%\) upper limits on the disc flux from the MCMC posterior distributions. The results are summarised in the individual fitting section of Table~\ref{tab:powerlaw_and_diskbb_spectral_fits}.

Although the individual fits yield somewhat different
$N_{\rm H}$ values, no clear systematic temporal trend
is observed. Motivated by the expectation of approximately
constant interstellar absorption over the observed interval,
we performed joint fits with a common $N_{\rm H}$, tying it across all observations while allowing the parameters of the power-law and multicolour blackbody disc components to vary independently between observations. This approach reduces the degeneracy between absorption and the disc component in the soft X-ray band, potentially allowing
us to better constrain the properties of the disc component. Similarly, we performed joint fits using both the absorbed
power-law and absorbed power-law plus multicolour blackbody disc models. The resulting common $N_{\rm H}$ values and global fit statistics are summarised in Table~\ref{tab:joint_fit_summary}, while the detailed spectral parameters for each observation are presented in the joint
fitting section of Table~\ref{tab:powerlaw_and_diskbb_spectral_fits}.

We note that in the joint fits, the disc component can be
constrained in nearly all observations. To facilitate the
analysis, we show the evolution of $\Gamma$, $kT_{\rm in}$,
the total flux, and the individual component fluxes in
Fig.~\ref{fig:spectral_parameter_evolution}. Overall, the photon index
remains around 1.6, consistent with the typical picture of
hard-only outbursts in BHXRBs. The disc temperature fluctuates
around 0.6~keV and appears to exhibit a gradual decline.
The total flux decreases progressively with time and is
dominated by the power-law component. During the early phase
of the outburst covered by our observations, the disc component
accounts for approximately one-quarter of the total flux,
and its flux also gradually decreases towards the end of
the observed period.

The individual fitting results for the two observations (NICER-240908 and EP-240911I) with
well-constrained disc components are also marked by stars in
Fig.~\ref{fig:spectral_parameter_evolution}. Notably, the
spectral parameters obtained from the two fitting approaches
are in good agreement for these observations, suggesting
that the results are relatively insensitive to the choice
of fitting strategy and are therefore robust. In contrast,
the constraints on the disc component in the remaining
observations are more strongly dependent on the adopted
fitting strategy.

\begin{table}
    \centering
    \renewcommand{\arraystretch}{1.25}
    \caption{Common hydrogen column densities and global fit statistics obtained from the joint spectral fits to the EP/FXT and NICER observations. P and PD denote the absorbed power-law and absorbed power-law plus multicolour blackbody disc models, respectively.}
    \label{tab:joint_fit_summary}
    \begin{tabular}{ccc}
        \toprule
        Model & $N_{\rm H}$ & Stat./dof \\
        & $(10^{22}\,\mathrm{cm}^{-2})$ & \\
        \midrule
        P  & $3.028^{+0.047}_{-0.046}$ & $3880.18/3711$ \\
        PD & $2.959^{+0.085}_{-0.085}$ & $3768.92/3671$ \\
        \bottomrule
    \end{tabular}
\end{table}

As shown in Fig.~\ref{fig:spectral_parameter_evolution}(c), the total fluxes obtained from the EP/FXT observations are
all below \(2.5\times10^{-10}\ {\rm erg\,s^{-1}\,cm^{-2}}\), whereas \citet{Cheng2025} reported fluxes exceeding
\(3.0\times10^{-10}\ {\rm erg\,s^{-1}\,cm^{-2}}\) during
the early phase of the outburst. This discrepancy is
plausibly related to calibration updates: reprocessing
EP-240906 with the earlier \texttt{FXTDAS/CALDB} combination
gives a flux of \(\sim3.16\times10^{-10}\
{\rm erg\,s^{-1}\,cm^{-2}}\), consistent with \citet{Cheng2025}.

\subsection{Parametric bootstrap test for the additional spectral component}

Although the \texttt{diskbb} parameters are well constrained in only two spectra in the individual fits, the fit statistic improves in many observations when the component is included. We tested whether these improvements require additional spectral structure or can arise from statistical fluctuations. To ensure that the statistical significance of the additional component in each observation is assessed independently of the other observations, we performed the statistical tests using the individual fits. A standard F-test is inappropriate because the \texttt{diskbb} flux lies on the boundary of the allowed parameter space under the null hypothesis, and its temperature is undefined when the component is absent \citep{protassov2002}. We therefore used a parametric bootstrap test, generating synthetic spectra from the null model and fitting each with both models.

For each observation, we first fitted the observed spectrum with the null model, \(\mathcal{M}_0={\tt TBabs*cflux*powerlaw}\), and recorded the best-fitting parameters and fit statistic. We then used this best-fitting model as the parent model and generated \(N=10^4\) simulated spectra. The simulations preserved the original response files, exposure time, spectral grouping, and background treatment. For NICER, the \texttt{SCORPEON} background models were included. The \texttt{SCORPEON} nuisance parameters that were free in the observed fit were re-optimised for each simulated spectrum under both models. Each simulated spectrum was refitted with the null model \(\mathcal{M}_0\) and with the alternative model, \(\mathcal{M}_1={\tt TBabs*(cflux*powerlaw+cflux*diskbb)}\). For each realisation, we quantified the improvement in the fit obtained by adding the additional component through the difference in fit statistic between the null and alternative models:
\begin{equation}
    \Delta s=s(\mathcal{M}_0)-s(\mathcal{M}_1)
\end{equation}
where \(s(\mathcal{M})\) denotes the minimum value of the adopted fit statistic obtained after fitting model \(\mathcal{M}\) to the same spectrum; \(s=\chi^2\) for EP/FXT and \(s=\mathrm{C\text{-}stat}\) for NICER. Thus, \(\Delta s>0\) indicates an improvement of \(\mathcal{M}_1\) over \(\mathcal{M}_0\).

This procedure yields the empirical distribution of \(\Delta s\) expected under the null hypothesis. We defined the \(p\)-value as the fraction of simulated spectra for which \(\Delta s_{\rm sim}\geq\Delta s_{\rm obs}\), using the standard add-one correction:
\begin{equation}
    p=\frac{k+1}{N+1}
\end{equation}
where \(k\) is the number of simulations satisfying \(\Delta s_{\rm sim}\geq\Delta s_{\rm obs}\).

\begin{figure*}
    \centering
    \includegraphics[width=0.98\textwidth]{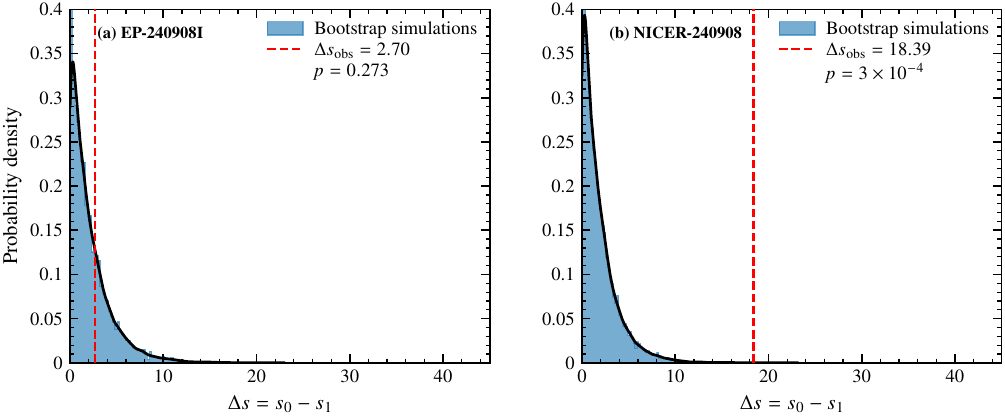}
    \caption{Representative parametric bootstrap results for EP-240908I and NICER-240908. Blue histograms show the simulated \(\Delta s\) distributions under the null model, and red dashed lines mark the observed \(\Delta s_{\rm obs}\). The corresponding bootstrap \(p\)-values are 0.273 and 0.0003, respectively.}
    \label{fig:bootstrap}
\end{figure*}

Fig.~\ref{fig:bootstrap} shows representative bootstrap results. For EP-240908I, adding the \texttt{diskbb} component improves the observed fit by \(\Delta\chi^2=2.70\). Among the $10^4$ spectra simulated from the power-law null model, 2725 produce an improvement at least this large, giving \(p\simeq0.273\). This indicates that the improvement obtained for the real EP-240908I data is not statistically significant.

NICER-240908 shows a different outcome. Only 2 of the 10,000 simulated spectra yield an improvement at least as large as that observed in the real data, implying \(p\simeq0.0003\). Within this bootstrap framework, the additional soft component in NICER-240908 is unlikely to be produced by statistical fluctuations alone.

We performed the bootstrap test for all 20 spectra, and the results are summarised in Table~\ref{tab:bootstrap}. Because multiple tests were performed, we used the Benjamini--Hochberg procedure \citep{benjamini1995} to control the false discovery rate (FDR) at 0.05. The 20 \(p\)-values were ranked in ascending order, and the largest \(i\) satisfying
\begin{equation}
    p_{(i)} \leq \frac{i}{20}\times 0.05
\end{equation}
was identified. All observations with \(p\leq p_{(i)}\) were then considered statistically significant.

\begin{table}
\centering
\caption{Results of the parametric bootstrap tests for the additional soft component. In the significance column, `True' indicates that the corresponding test is classified as statistically significant after applying the Benjamini--Hochberg procedure, whereas `False' indicates that it is not significant.}
\begin{tabular}{cccc}
\toprule
Observation & $\Delta S_{\rm obs}$ & $p~(10^{-3})$ & significance \\
\midrule
EP-240906    & 10.89 & 7.1   & True  \\
NICER-240907 & 0.18  & 756.0 & False \\
EP-240907    & 8.33  & 20.0  & True  \\
NICER-240908 & 18.39 & 0.3 & True \\
EP-240908I   & 2.70  & 272.6 & False \\
EP-240908II  & 12.44 & 3.1   & True  \\
NICER-240909 & 6.92  & 28.6  & False  \\
EP-240909I   & 2.60  & 265.1 & False \\
EP-240909II  & 9.30  & 10.0  & True  \\
EP-240910I   & 6.08  & 52.6  & False \\
EP-240910II  & 4.38  & 181.7 & False \\
EP-240911I   & 14.63 & 1.6   & True  \\
EP-240911II  & 6.56  & 29.7  & False \\
NICER-240912 & 0.50  & 670.4 & False \\
EP-240912    & 9.45  & 10.5  & True  \\
EP-240913I   & 5.83  & 62.5  & False \\
EP-240913II  & 5.81  & 53.6  & False \\
EP-240914    & 8.84  & 12.6  & True  \\
EP-240915    & 8.49  & 12.3  & True  \\
EP-240917    & 5.52  & 45.1  & False \\
\bottomrule
\end{tabular}
\label{tab:bootstrap}
\end{table}

After accounting for multiple comparisons, nine of the 20 spectra show statistically significant evidence that the absorbed power-law continuum alone is insufficient when tested against the \texttt{diskbb}-form alternative. This establishes additional spectral structure in these observations, but not its physical origin. For all spectra classified as significant, no more than 2\% of the simulations generated under the null model produced a fit improvement larger than that observed in the real data.

\subsection{Alternative spectral descriptions of the additional component}
The bootstrap analysis shows that an additional spectral component is required in a statistical sense in 9 of the 20 spectra. Although its spectral shape can be described by \texttt{diskbb}, such a statistical requirement does not by itself imply a physical identification with a standard geometrically thin accretion disc.

\begin{figure*}
    \centering
    \includegraphics[width=0.98\textwidth]{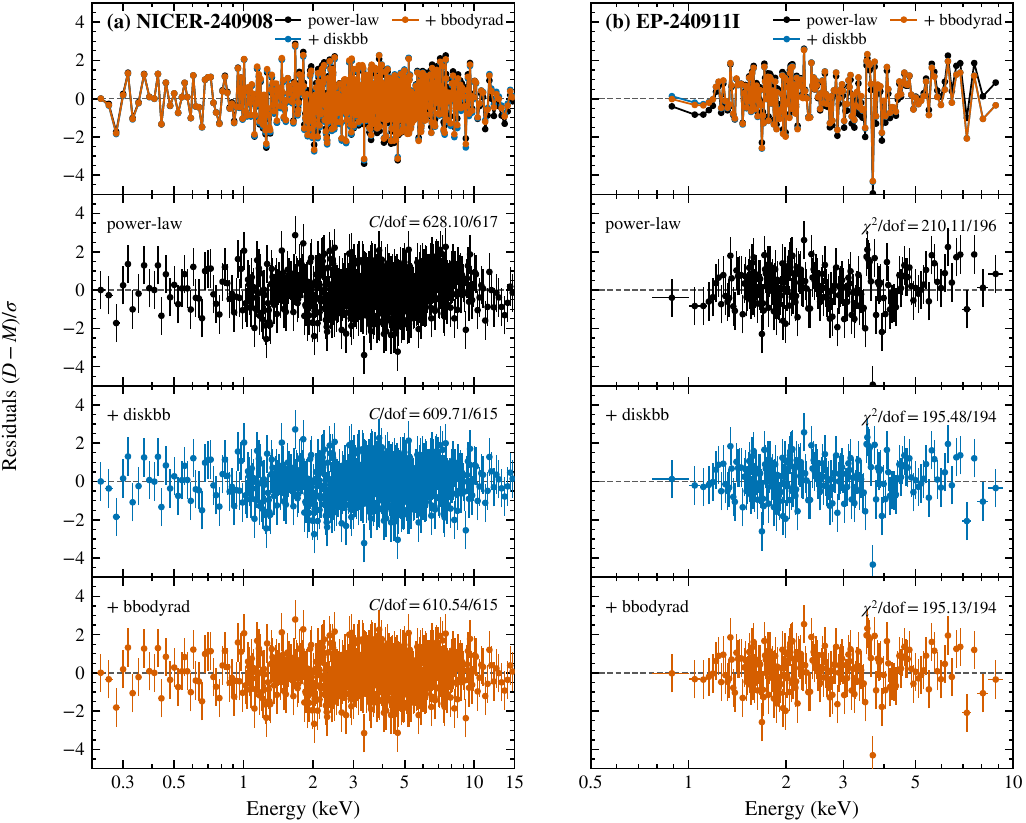}
    \caption{Residuals of NICER-240908 and EP-240911I under the absorbed power-law model and two augmented thermal descriptions. The black residuals correspond to the baseline absorbed power-law model, while the blue and orange residuals correspond to the baseline model with an additional \texttt{diskbb} and \texttt{bbodyrad} component, respectively. The top panel directly compares the residuals obtained from all three models.}
    \label{fig:alternative_model_residuals}
\end{figure*}

We therefore examined an alternative thermal description for NICER-240908 and EP-240911I, where the additional component is both statistically required and sufficiently well constrained for its spectral shape to be tested. Specifically, we replaced \texttt{diskbb} with the single-temperature blackbody model \texttt{bbodyrad} and performed MCMC sampling with chains of $1.28\times10^{5}$ steps. The best-fitting results are presented in Table~\ref{tab:alternative_models}, and the corresponding residuals are shown in Fig.~\ref{fig:alternative_model_residuals}.

\begin{table}
\begin{center}
\caption{Best-fitting results for alternative thermal descriptions of the additional spectral component in NICER-240908 and EP-240911I. For the \texttt{diskbb} model, $kT$ denotes the inner-disc temperature $kT_{\rm in}$, while for \texttt{bbodyrad} it denotes the blackbody temperature $kT_{\rm bb}$.}
\renewcommand{\tabcolsep}{3.5pt}
\renewcommand{\arraystretch}{1.25}
\begin{tabular}{ccccc}
\toprule
Observation & Model & $\Gamma$ & $kT$ & Stat./dof \\
& & & (keV) & \\
\midrule
NICER-240908 & \texttt{diskbb} & $1.71^{+0.21}_{-0.24}$ & $0.64^{+0.11}_{-0.15}$ & 609.71/615 \\
& \texttt{bbodyrad} & $1.82^{+0.12}_{-0.14}$ & $0.44^{+0.06}_{-0.08}$ & 610.54/615 \\
\midrule
EP-240911I & \texttt{diskbb} & $1.80^{+0.30}_{-0.35}$ & $0.50^{+0.14}_{-0.13}$ & 195.48/194 \\
& \texttt{bbodyrad} & $1.82^{+0.25}_{-0.29}$ & $0.38^{+0.08}_{-0.08}$ & 195.13/194 \\
\bottomrule
\end{tabular}
\label{tab:alternative_models}
\end{center}
\end{table}

The residual comparison is consistent with the conclusion drawn from the bootstrap tests. In both spectra, the inclusion of an additional thermal component reduces the residual structure and improves the overall fit statistic. However, the residual patterns obtained with \texttt{diskbb} and \texttt{bbodyrad} are nearly indistinguishable. The spectra therefore require additional curvature, but the residuals alone do not uniquely determine the physical form of the component.

This degeneracy is important for the physical interpretation. The successful \texttt{bbodyrad} fits show that the additional curvature is compatible with thermal emission, but they do not uniquely favour the multicolour-disc interpretation represented by \texttt{diskbb}. The component should therefore not be identified with a standard thin disc solely on the basis of the spectral fits, and its physical origin must instead be assessed together with the broader spectral evolution and timing constraints.

\section{Physical implications and limitations of the standard thin disc interpretation}

\subsection{Inner disc radius and mass--distance constraints}
Because the spectral fits alone do not identify the component's physical origin, we first examine the consequences of a standard thin-disc interpretation. In our spectral fitting, \texttt{cflux} replaced the intrinsic \texttt{diskbb} normalisation. For a given disc temperature, these quantities are uniquely related, so the fitted flux must be converted back to \(N_{\rm diskbb}\) before deriving physical constraints.

For a fixed $T_{\rm in}$, the \texttt{diskbb} spectrum is linear in its
normalisation $N_{\rm diskbb}$ \citep{mitsuda1984,arnaud1996}:
\begin{equation}
    S(E;T_{\rm in},N_{\rm diskbb}) \propto N_{\text{diskbb}}\int_{0}^{T_{\text{in}}}\left(\frac{T}{T_{\text{in}}}\right)^{-11/3}B(E;T)\frac{\text{d}T}{T_{\text{in}}}
\end{equation}
where \(S(E;T_{\rm in},N_{\rm diskbb})\) is the model energy-flux
spectrum, and \(B(E;T)=2E^3[h^3c^2(\exp(E/kT)-1)]^{-1}\) is the Planck function. The \texttt{diskbb} normalisation is defined as:
\begin{equation}
    N_{\rm diskbb} = \left(\frac{R_{\rm in,app}}{D_{10}}\right)^2 \cos i
    \label{eq:N_diskb_Rapp}
\end{equation}
where \(R_{\rm in,app}\) is the apparent inner disc radius in km, \(D\) is the source distance, \(D_{10}=D/(10\,{\rm kpc})\), and \(i\) is the system inclination. The physical inner disc radius is related to the apparent radius through
\begin{equation}
     R_{\rm in} = \xi f_{\rm col}^{2}R_{\rm in,app} ,
     \label{eq:rin_rapp}
\end{equation}
where \(\xi\simeq0.412\) is the inner boundary correction factor \citep{kubota1998} and \(f_{\rm col}=1.7\) is the adopted colour correction factor \citep{shimura1995}.
Within the energy range considered in our analysis, the \texttt{diskbb} flux can be written as
\begin{equation}
    \begin{aligned}
F_{0.5-10\,{\rm keV}}
&=
\int_{0.5\,{\rm keV}}^{10\,{\rm keV}}
S(E;T_{\rm in},N_{\rm diskbb})\,{\rm d}E \\
&=
N_{\rm diskbb}
\int_{0.5\,{\rm keV}}^{10\,{\rm keV}}
S(E;T_{\rm in},1)\,{\rm d}E .
\end{aligned}
\end{equation}

We therefore define
\begin{equation}
    F_{\rm unit}(T_{\rm in}) = \int_{0.5\,{\rm keV}}^{10\,{\rm keV}} S(E;T_{\rm in},1)\,{\rm d}E,
\end{equation}
so that the equivalent \texttt{diskbb} normalisation can be recovered directly from the fitted disc flux as
\begin{equation}
    N_{\rm diskbb} = \frac{F_{0.5-10\,{\rm keV}}} {F_{\rm unit}(T_{\rm in})}.
    \label{eq:Ndisk_flux}
\end{equation}

In practice, we apply Eqs.~\ref{eq:N_diskb_Rapp}, \ref{eq:rin_rapp}, and \ref{eq:Ndisk_flux} to each MCMC sample, propagating the joint posterior of disc flux and \(T_{\rm in}\) into \(N_{\rm diskbb}\) and then, for an assumed inclination, into \(R_{\rm in}/D_{10}\).

\begin{figure}
    \centering
    \includegraphics[width=0.98\columnwidth]{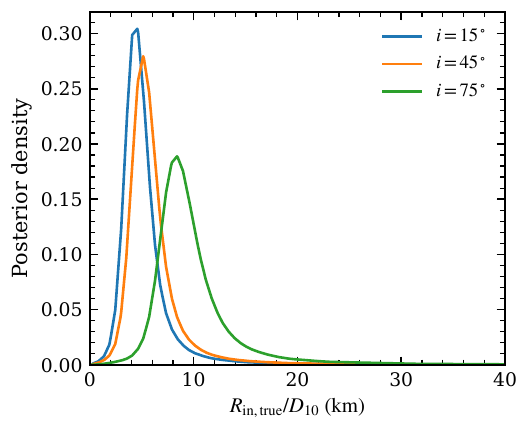}
    \caption{Posterior distributions of the corrected inner-disc radius
$R_{\rm in}/D_{10}$ inferred from the NICER-240908 spectrum under the
standard thin-disc interpretation. The blue, orange, and green curves
correspond to assumed inclinations of $i=15^\circ$, $45^\circ$, and
$75^\circ$, respectively.}
    \label{fig:rin_over_d10_posterior}
\end{figure}

Because the inclination, black hole spin, mass, and distance remain unknown, we adopt three representative inclinations, \(i=15^\circ\), \(45^\circ\), and \(75^\circ\). Using the posterior samples from the individual spectral fit
to NICER-240908 as the example, the resulting \(R_{\rm in}/D_{10}\) posteriors are shown in Fig.~\ref{fig:rin_over_d10_posterior}.

The constraint on \(R_{\rm in}/D_{10}\) can then be mapped onto the black hole mass--distance (\(M-D\)) plane. For a given inclination \(i\) and dimensionless spin \(a_*\), we require the radius associated with the thermal component to be no smaller than the Kerr ISCO:
\begin{equation}
    R_{\rm in} \geq R_{\rm ISCO}(M,a_*)
\end{equation}

\begin{figure*}
    \centering
    \includegraphics[width=0.98\textwidth]{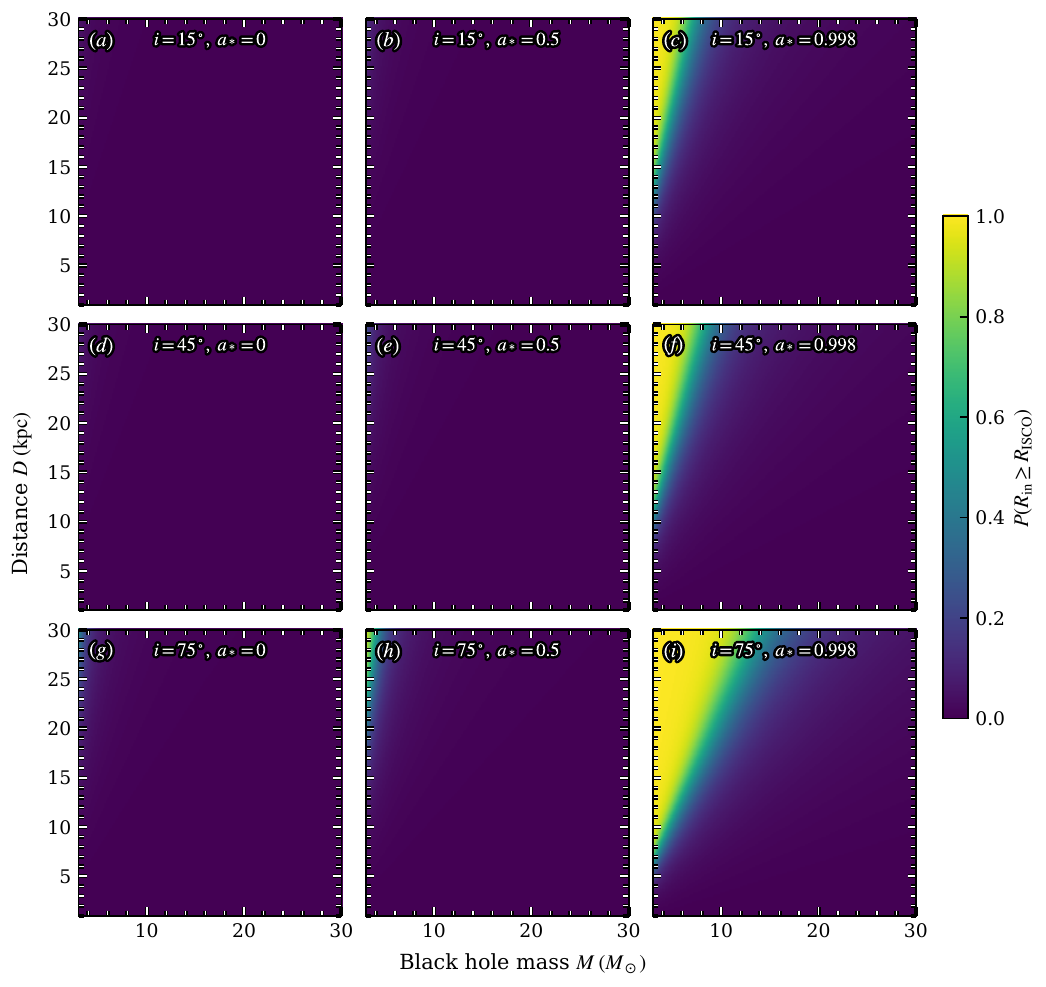}
    \caption{Mass--distance compatibility maps derived from the NICER-240908
inner disc radius posterior under the standard thin disc interpretation.
Rows correspond to assumed inclinations of $i=15^\circ$, $45^\circ$,
and $75^\circ$, while columns correspond to black-hole spins of
$a_*=0$, $0.5$, and $0.998$. The colour scale gives the fraction of
posterior samples satisfying $R_{\rm in}\geq R_{\rm ISCO}$ at each
point in the $M-D$ plane, with larger values indicating greater
compatibility with the inferred inner radius.}
    \label{fig:md_compatibility}
\end{figure*}

For each point in the \(M-D\) plane, we calculate the fraction of \(R_{\rm in}/D_{10}\) posterior samples that satisfy this condition. This yields the compatibility maps in Fig.~\ref{fig:md_compatibility}. These maps are not posterior probability distributions of black hole mass and distance; they only quantify compatibility with the inferred radius under the adopted disc model and geometry.

Under the standard-disc assumption, Fig.~\ref{fig:md_compatibility} disfavors low-inclination, low-spin combinations, for which many plausible \(M-D\) pairs imply \(R_{\rm in}<R_{\rm ISCO}\). Higher inclinations and spins more readily allow a stellar-mass black hole at a Galactic distance. Thus, if adopted, the standard-disc interpretation provides conditional constraints on the otherwise poorly known system parameters.

\subsection{Challenges for the standard thin disc interpretation}
We next combine the spectral constraints with the previously reported
timing properties. NICER-240908 and EP-240911I give qualitatively similar
inner-disc scales where the additional thermal component is well
constrained, so we use NICER-240908 as a representative example.

As an illustrative case within the region of parameter space that remains
compatible with a Galactic stellar-mass black hole in
Fig.~\ref{fig:md_compatibility}(i), we adopt
$D=20~{\rm kpc}$, $M=8\,M_\odot$, $i=75^\circ$, and $a_*=0.998$.
Combining these values with the $R_{\rm in}/D_{10}$ posterior inferred
from NICER-240908 gives a characteristic inner disc radius of
\begin{equation}
    R_{\rm in}\simeq17.92~{\rm km}\simeq1.52\,R_g,
    \label{eq:Rin_Rg}
\end{equation}
where \(R_g=GM/c^2\) is the gravitational radius. 

For a prograde equatorial orbit around a Kerr black hole, the ISCO radius
is given by \citep{bardeen1972}
\begin{equation}
    R_{\rm ISCO}=r_{\rm ISCO}R_g,
    \label{eq:Risco_risco}
\end{equation}
where
\begin{equation}
    r_{\rm ISCO}
    =
    3+Z_2-
    \sqrt{(3-Z_1)(3+Z_1+2Z_2)}
    \label{eq:risco_kerr}
\end{equation}
with
\begin{equation}
    Z_1 =
    1+(1-a_*^2)^{1/3}
    \left[
    (1+a_*)^{1/3}+(1-a_*)^{1/3}
    \right]
\end{equation}
and
\begin{equation}
    Z_2 =
    \sqrt{3a_*^2+Z_1^2}.
\end{equation}
For the adopted $M=8\,M_\odot$ and $a_*=0.998$, this gives
\begin{equation}
    R_{\rm ISCO}\simeq14.61~{\rm km}\simeq1.24\,R_g.
    \label{eq:RISCO_Rg}
\end{equation}

Combining Eqs.~\ref{eq:Rin_Rg} and~\ref{eq:RISCO_Rg}, we obtain
\begin{equation}
    R_{\rm in}\simeq1.23\,R_{\rm ISCO}.
\end{equation}
This radius estimate is based on the phenomenological \texttt{diskbb}
prescription and does not include relativistic transfer effects. It is
therefore approximate, particularly for high spin and inclination, but it
would place the thermal emitting region very close to the ISCO.

\citet{Cheng2025} reported a persistent \(\sim0.04\) Hz QPO during the outburst, overlapping with the observations analysed here. If this QPO is associated with Lense--Thirring precession
\citep[e.g.][]{stella1998, ingram2009, ingram2020}, a characteristic
precession radius can be estimated from the test-particle nodal-precession
frequency,
\begin{equation}
    \nu_{\rm LT}(r)
    =
    \frac{c^3}{2\pi GM}
    \frac{1}{r^{3/2}+a_*}
    \left[
    1-
    \left(
    1-\frac{4a_*}{r^{3/2}}
    +\frac{3a_*^2}{r^2}
    \right)^{1/2}
    \right],
\end{equation}
where \(r=R/R_g\). For \(M=8\,M_\odot\), \(a_*=0.998\), and
\(\nu_{\rm LT}=0.04\) Hz, this gives \(r\simeq56.61\). This characteristic precession radius is substantially larger than the spectrally inferred \(R_{\rm in}\simeq1.52\,R_g\). This comparison suggests a
spectral--timing tension under the simplest test-particle interpretation. In global hot-flow precession models, the QPO frequency also depends on the radial extent and surface-density profile of the hot flow \citep{ingram2009,ingram2020}. The characteristic radius therefore cannot be identified directly with the thin-disc inner edge, but these models generally require a radially extended hot inner flow associated with a truncated-disc geometry \citep{done2007, shi2014}.

Thus, a strict standard-disc interpretation of the soft component is difficult to reconcile with the low-frequency timing signal in a simple geometry. Either the QPO is not produced by standard Lense--Thirring precession, or the soft component does not correspond straightforwardly to emission from a standard thin disc. This tension motivates an alternative in which the thermal component arises from a finite cold disc formed by condensation within the hot accretion flow \citep{meyer2007,liu2007}.

\section{Re-condensed inner disc as an alternative origin of the additional component}
The spectral analysis does not uniquely identify the additional component with a standard thin disc. We therefore explore, as a conditional physical interpretation, whether the observed thermal-like component can be associated with a compact re-condensed inner disc coexisting with an extended hot flow, and derive the corresponding mapping between the phenomenological \texttt{diskbb} parameters and the physical disc quantities.

\subsection{Phenomenological mapping to \texttt{diskbb}}

\begin{figure*}
    \centering
    \includegraphics[width=0.98\textwidth]{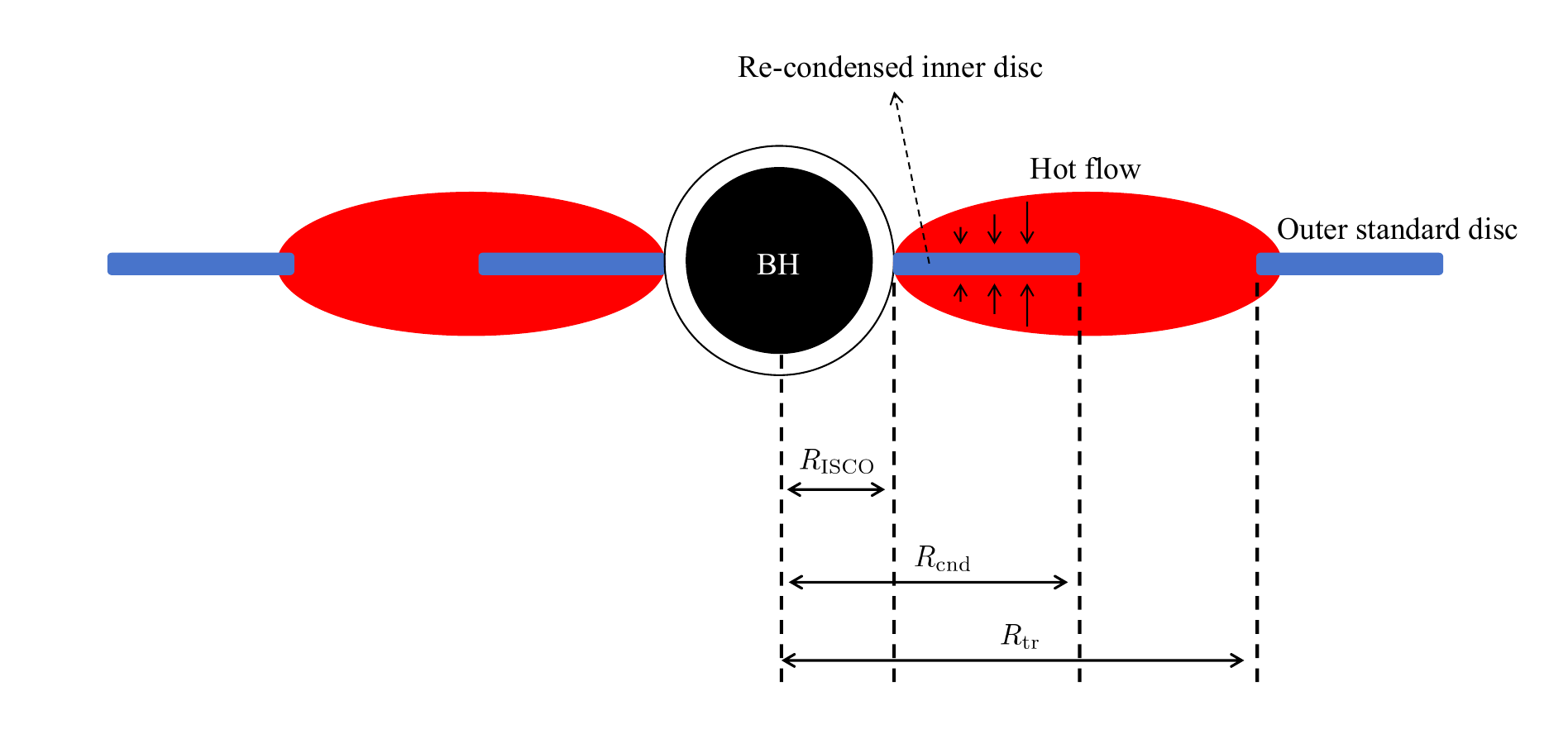}
    \caption{Schematic geometry of the re-condensation scenario. A compact re-condensed inner disc extends from \(R_{\rm ISCO}\) to \(R_{\rm cnd}\), while a radially extended hot flow coexists with the inner disc and connects to the truncated outer standard disc. \(R_{\rm tr}\) denotes the truncation radius of the outer standard disc. The geometry is schematic and not to scale.}
    \label{fig:recnd_geometry}
\end{figure*}
\begin{figure*}
    \centering
    \includegraphics[width=0.98\textwidth]{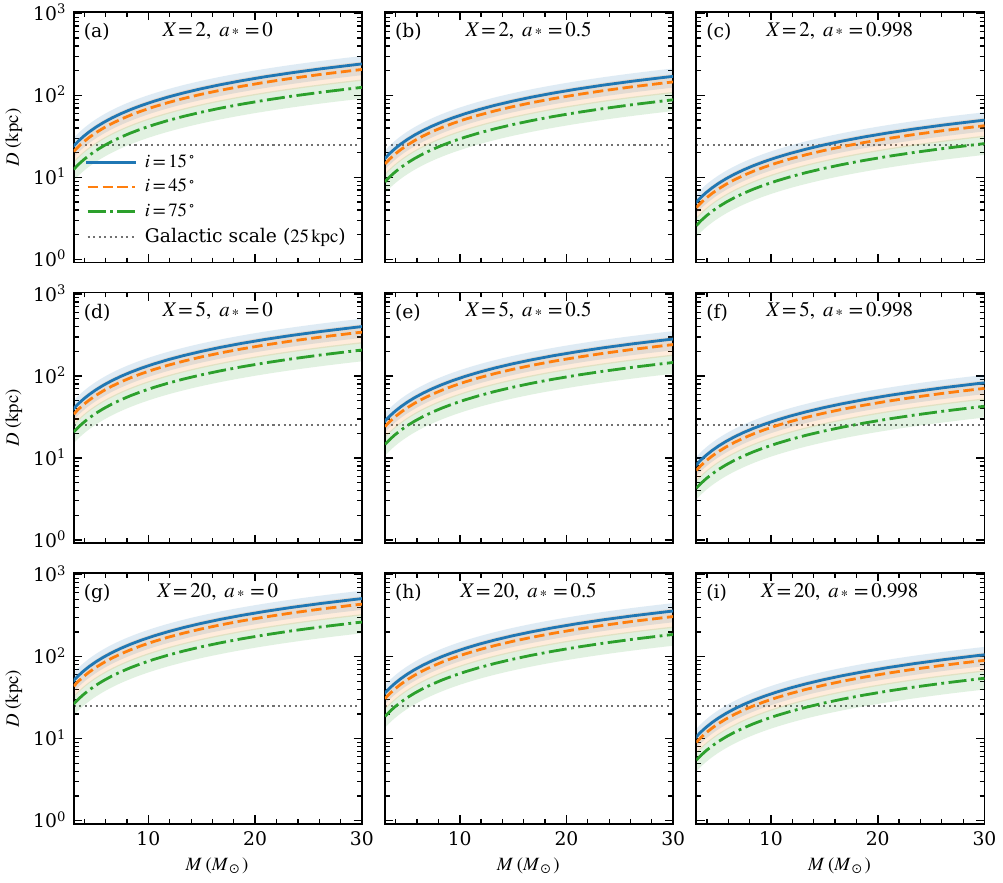}
    \caption{Conditional $M$--$D$ relations inferred for $X=2$, 5, and 20 and black hole spins $a_*=0$, 0.5, and 0.998. The three curves in each panel correspond to \(i=15^\circ\), \(45^\circ\), and \(75^\circ\), shown as the blue solid, orange dashed, and green dash-dotted lines, respectively, with the shaded bands representing the 68\% posterior intervals propagated from the recovered $N_{\rm diskbb}$ distribution; the dotted horizontal line marks a representative Galactic distance scale of 25 kpc.}
    \label{fig:MD_grid}
\end{figure*}

\begin{figure}
    \centering
    \includegraphics[width=0.98\columnwidth]{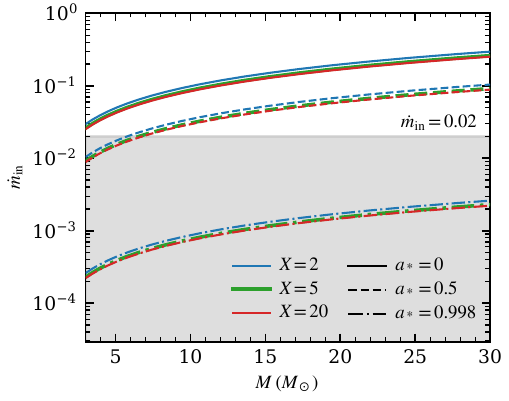}
    \caption{Eddington-scaled inner disc accretion rate $\dot m_{\rm in}$ as a function of black hole mass for different $X$ and $a_*$. Colours denote $X=2$, 5, and 20, while solid, dashed, and dash-dotted curves correspond to $a_*=0$, 0.5, and 0.998, respectively; only the posterior median relations are shown, and the shaded region marks $\dot m_{\rm in}<0.02$ as a representative reference scale for qualitative comparison. }
    \label{fig:mdot_M}
\end{figure}

We consider a finite cool inner disc extending from $R_{\rm ISCO}$ to a
condensation radius $R_{\rm cnd}$ (see Fig.~\ref{fig:recnd_geometry}). In this picture, matter condenses
continuously from the surrounding hot flow onto the cool disc, so that the
inward disc accretion rate increases towards the black hole. We define
\begin{equation}
    x=\frac{R}{R_{\rm ISCO}}, \qquad
    X=\frac{R_{\rm cnd}}{R_{\rm ISCO}},
\end{equation}
where \(R\) is the cylindrical radial coordinate in the disc plane, and we write
\begin{equation}
    \dot M_{\rm d}(x)=\dot M_{\rm in}m(x),
\end{equation}
where $m(1)=1$ and $m(X)=0$. As a minimal prescription, we adopt
\begin{equation}
    m(x)=\frac{X-x}{X-1}.
    \label{eq:m_linear}
\end{equation}
The physical motivation for this choice and the full derivation of the
disc flux profile are given in Appendix~\ref{app:cnd_derivation}.

Under Keplerian rotation, local angular-momentum deposition by the
condensing material, and a zero-torque boundary at $R_{\rm ISCO}$, the
resulting temperature profile can be mapped approximately onto the
phenomenological \texttt{diskbb} parameters. Matching the bolometric flux
and characteristic colour temperature gives
\begin{equation}
    R_{\rm ISCO}
    =\xi_{\rm cnd}(X)f_{\rm col}^{2}R_{\rm in,app},
    \label{eq:Risco_Rinapp}
\end{equation}
where $R_{\rm in,app}$ is the apparent \texttt{diskbb} radius,
$f_{\rm col}$ is the colour-correction factor, and $\xi_{\rm cnd}(X)$
accounts for the finite radial extent and non-standard temperature profile
of the re-condensed disc. Its detailed expression is derived in
Appendix~\ref{app:cnd_derivation}. For an increasingly extended disc,
$\xi_{\rm cnd}$ approaches the standard thin-disc value:
\begin{equation}
    \lim_{X\to\infty}\xi_{\rm cnd}(X)\simeq0.412.
\end{equation}

Using Eqs.~\ref{eq:N_diskb_Rapp} and \ref{eq:Risco_risco}, Eq.~\ref{eq:Risco_Rinapp}
becomes
\begin{equation}
    r_{\rm ISCO}\frac{GM}{c^2}
    =
    \xi_{\rm cnd}(X)f_{\rm col}^{2}
    D_{10}
    \sqrt{\frac{N_{\rm diskbb}}{\cos i}}~\text{km}
    .
    \label{eq:Ndisk_M_D}
\end{equation}
Thus, for specified $a_*$, $i$, and $X$, the recovered
\texttt{diskbb} normalisation defines a conditional $M$--$D$ relation.

The fitted colour temperature provides a second constraint,
\begin{equation}
    T_{\rm in}^{\rm fit}
    =
    f_{\rm col}
    \left(
    \frac{3GM\dot M_{\rm in}}
         {8\pi\sigma R_{\rm ISCO}^{3}}
    \right)^{1/4}
    \Phi_{\max}^{1/4},
    \label{eq:Tin_M_Mdot}
\end{equation}
where $\Phi_{\max}$ characterises the maximum of the dimensionless
dissipation profile derived in Appendix~\ref{app:cnd_derivation}.
This relation determines the corresponding $\dot M_{\rm in}$--$M$
constraint. 

We stress that this mapping is phenomenological. The true condensation
profile should be obtained from a self-consistent disc--corona calculation,
whereas Eq.~\ref{eq:m_linear} is adopted only as the simplest
boundary-preserving prescription. The parameter constraints below are
therefore conditional on this assumed geometry.

\subsection{Constraints on the physical parameters of the system}
To explore the physical parameter space allowed by re-condensation, we
consider three representative disc extents, $X=2$, 5, and 20. We also
adopt inclinations of $i=15^\circ$, $45^\circ$, and $75^\circ$, and
black hole spins of $a_*=0$, 0.5, and 0.998.

Using the NICER-240908 posterior samples from the individual spectral fit adopted in Section~4, we propagate the recovered \(N_{\rm diskbb}\) and \(T_{\rm in}\) distributions through Eqs.~\ref{eq:Ndisk_M_D} and~\ref{eq:Tin_M_Mdot}. This yields the conditional
$M$--$D$ relations shown in Fig.~\ref{fig:MD_grid} and the corresponding
$\dot m_{\rm in}$--$M$ relations shown in Fig.~\ref{fig:mdot_M}. Here we define the
dimensionless inner disc accretion rate as
\begin{equation}
    \dot m_{\rm in}=\frac{\dot M_{\rm in}}{\dot M_{\rm Edd}},\qquad\dot M_{\rm Edd}=\frac{L_{\rm Edd}}{0.1c^2}.
\end{equation}
The factor 0.1 is adopted as a conventional fiducial radiative efficiency in defining the Eddington accretion rate. It is used only for normalisation and should not be interpreted as the actual radiative efficiency of the flow, which may depend on black-hole spin and accretion geometry.

Fig.~\ref{fig:MD_grid} shows that changing $X$ produces only a modest
shift in the inferred \(M-D\) relation at fixed spin, whereas spin has a
stronger effect on the normalisation. For fixed $X$, $a_*$, and $i$, the
required distance increases approximately linearly with black hole mass,
and larger inclinations generally allow smaller distances.

For much of the explored parameter space, a stellar-mass black hole would
lie at a relatively large distance, often above \(\sim25\) kpc. The
requirement becomes less restrictive for a compact re-condensed disc and
a rapidly rotating black hole. Low $X$ and high $a_*$, especially at
large inclination, allow a substantial part of the parameter space to
remain compatible with both a stellar-mass black hole and a Galactic
distance. A configuration similar to Fig.~\ref{fig:MD_grid}(c) is viable
within the adopted model, although the present constraints do not uniquely
determine $X$, $a_*$, or $i$.

A similar dependence on $X$ and $a_*$ appears in the
$\dot m_{\rm in}$--$M$ relations in Fig.~\ref{fig:mdot_M}. For low $X$
and low spin, $\dot m_{\rm in}$ can reach \(\sim0.1\). Because this is
only the accretion rate carried by the re-condensed disc, with additional
flow possibly remaining in the hot phase, such solutions imply a high
overall accretion rate. They are therefore less compatible with a weak,
hard-only outburst, since disc evaporation models predict a hard-to-soft
transition once the accretion rate exceeds the maximum evaporation rate,
typically a few per cent of Eddington but dependent on disc-corona
parameters and hysteresis \citep{meyer2000,liu2005,qiao2009}.

By contrast, low-\(X\), high-spin solutions yield
\(\dot m_{\rm in}\sim10^{-3}\). Such low inner-disc accretion rates are
compatible with a hot-flow-dominated hard-only outburst and match the
observed accretion state better within the present model. For
\(a_*=0.998\), however, relativistic effects near the ISCO become
important, so the absolute values inferred from this Newtonian treatment
remain approximate.

A compact re-condensed disc also offers a qualitative explanation for the spectral degeneracy found in Section~3.4. For a small \(X\), the emitting region spans only a narrow radial range and samples a limited temperature range, so its integrated spectrum is expected to become more similar to a single-temperature blackbody. This is qualitatively consistent with the comparable \texttt{diskbb} and \texttt{bbodyrad} fits.

These constraints are model-dependent and should not be read as a unique
physical reconstruction of the system. The present calculation omits
self-consistent relativistic and disc-corona coupling effects, so the
inferred ranges are mainly indicative of the region allowed within the
adopted scenario.

\subsection{Accretion geometry and the origin of the low-frequency QPO}
Taken together, the mass--distance and accretion-rate relations show that a re-condensed disc can accommodate a Galactic stellar-mass black hole while maintaining a weak cold inner-disc flow over part of the explored parameter space. This motivates a geometry in which the soft component could originate from a compact disc formed locally by re-condensation, not from continuous inward extension of the outer thin disc.

In this picture, the outer standard thin disc remains truncated at a relatively
large radius, while a geometrically thick hot flow extends inward. A small
cold disc forms near the ISCO through condensation within this hot flow.
The inner cold disc therefore does not require the outer thin disc to
reach the ISCO, and it does not remove the extended hot flow invoked in
many low-frequency QPO models.

This geometry can reconcile the soft spectral component with the persistent
\(\sim0.04\) Hz QPO reported by \citet{Cheng2025}. If the QPO traces
Lense--Thirring precession of the hot flow \citep[e.g.][]{ingram2009,ingram2020},
the precessing region must extend well beyond the compact re-condensed
disc. This is possible because \(R_{\rm cnd}\) sets the outer edge of the re-condensed inner disc, not the truncation radius of the outer disc. The hot flow can remain extended to tens
of gravitational radii while a much smaller cold disc survives near the
ISCO.

This interpretation remains qualitative. The global Lense--Thirring
precession frequency depends on the radial extent, surface-density profile,
and dynamical coupling of the hot flow, and an embedded cold disc may also
modify the precession. A self-consistent spectral--timing calculation is
needed to test whether the observed \(0.04\) Hz QPO can be reproduced
quantitatively.

\section{Conclusions}
We have analysed selected EP and NICER observations of the black hole
X-ray binary candidate EP J182730.0-095633 during its September 2024
outburst, focusing on the origin of the additional soft component and its
connection to the accretion geometry. Our main conclusions are as follows:

\begin{enumerate}

\item
No clear state transition is found over the interval analysed here. The
source remains in a hard, power-law-dominated state throughout the
observations, consistent with a faint hard-only outburst.

\item
Of the 20 spectra analysed, 9 show statistically significant evidence
for additional spectral structure beyond an absorbed power-law in the
parametric bootstrap tests after correction for multiple comparisons.
Among these, only NICER-240908 and EP-240911I yield
well-constrained parameters for the additional component in the individual fits. By adopting a common
$N_{\rm H}$ in the joint fits, the disc component can be
constrained in nearly all observations. The spectral parameters
of NICER-240908 and EP-240911I are consistent between the two
fitting approaches, demonstrating the robustness of their
results, whereas the constraints on the disc component in
the remaining observations are more sensitive to the adopted
fitting strategy.
In these two spectra, the excess can be described by \texttt{diskbb}, although a
single-temperature blackbody provides a statistically acceptable
alternative, so the spectral fits alone do not uniquely identify its
physical origin.

\item
Under the standard thin-disc interpretation, low-spin
($a_*\sim0$), low-inclination ($i\sim15^\circ$) configurations place the
inferred disc inner radius inside the ISCO over the Galactic
stellar-mass parameter space. By contrast, high-spin
($a_*=0.998$), high-inclination ($i=75^\circ$) configurations allow the
disc to remain just outside the ISCO. For the representative choice
$M=8\,M_\odot$ and $D=20$ kpc, we obtain
$R_{\rm in}\simeq17.9$ km $\simeq1.52\,R_g\simeq1.23\,R_{\rm ISCO}$.
The inferred compact scale is therefore strongly dependent on the
assumed system parameters.

\item
This compact spectral scale is difficult to reconcile with the persistent
$\sim0.04$ Hz QPO if the QPO is associated with Lense--Thirring
precession. For the same representative $M=8\,M_\odot$ and
$a_*=0.998$, a simple test-particle nodal-precession estimate corresponds
to a characteristic radius of $\sim56.61\,R_g$, much larger than the
$\sim1.52\,R_g$ spectral scale. This discrepancy motivates a geometry
in which a compact cold component coexists with a radially extended
hot flow, although the QPO radius should not be identified directly
with the thin-disc inner edge.

\item
A compact re-condensed inner disc provides such an alternative
interpretation. Within the simplified model explored here, compact
configurations with small $X=R_{\rm cnd}/R_{\rm ISCO}$, high spin
($a_*=0.998$), and high inclination ($i=75^\circ$) permit
stellar-mass black-hole solutions at distances of approximately
$1$--$25$ kpc. The corresponding inner-disc accretion rate can be as
low as $\dot m_{\rm in}\sim10^{-3}$, consistent with a faint,
hot-flow-dominated outburst. These constraints remain conditional on
the adopted re-condensation prescription and should be regarded as
indicative rather than precise measurements of the system parameters.

\end{enumerate}

Overall, the spectral and timing properties are consistent with a weak
thermal component coexisting with a predominantly hot inner flow, without
requiring the outer standard thin disc to extend continuously to the ISCO.
The re-condensation scenario therefore offers a qualitative framework
linking the soft component, the low-frequency QPO, and the faint
outburst.

More detailed optical and infrared observations will be important for
testing this picture. Dynamical constraints on the orbital period,
donor-star radial velocity, and mass function could provide an independent
mass estimate and, with inclination and distance constraints, test the
parameter space inferred from the spectra. Near-infrared observations may
be especially valuable for this highly absorbed source. Future progress
will also require self-consistent calculations of condensation,
relativistic radiative transfer, and spectral--timing coupling.

\section*{Acknowledgements}
This research is based on data from the EP mission, a project led by the Chinese Academy of Sciences (CAS) in collaboration with ESA, MPE, and CNES. We thank the EP team for maintaining the mission and providing the data and analysis software. We acknowledge data and software from the NICER mission, provided by the High Energy Astrophysics Science Archive Research Center (HEASARC), a service of the Astrophysics Science Division at NASA/GSFC. This work is supported by the National Natural Science Foundation of China (NSFC) under grant Nos. 12373043, 12063001, 12303078, 12403025, the Hainan Provincial Natural Science Foundation of China under grant Nos. 124CXTD422 and 424QN216, and the `New Stars of the South Sea' Education Platform in Hainan Province (2025NHXX207).

\section*{Data Availability}

The data used in this work are available in the HEASARC archive (\url{https://heasarc.gsfc.nasa.gov}) and the \textit{Einstein Probe} Science Center (\url{https://ep.bao.ac.cn}). The processed data products generated in this work will be shared on reasonable request to the corresponding author.



\bibliographystyle{mnras}
\bibliography{reference} 



\appendix

\section{Spectral fitting results}
Table~\ref{tab:comparison_spectral_fits} presents the detailed spectral fitting results for all 20 observations using both the independent and joint fitting approaches. In the independent fits, $N_{\rm H}$ is allowed to vary between observations, whereas in the joint fits, $N_{\rm H}$ is tied across all observations within each model; the common column densities and global fit statistics are given in Table~\ref{tab:joint_fit_summary}. The results are presented side by side to facilitate a direct comparison of the spectral parameters
obtained using the two fitting approaches.
\begin{table*}
    \centering
    \renewcommand{\arraystretch}{1.25}
    \setlength{\tabcolsep}{4.5pt}
    \caption{Comparison of the individual and joint spectral fitting results for the EP/FXT and NICER observations. P and PD denote the absorbed power-law and absorbed power-law plus multicolour blackbody disc models, respectively. The column densities ($N_\text{H}$) are in units of $10^{22}\,\mathrm{cm^{-2}}$ and the disc temperatures ($kT_{\text{in}}$) are in keV. $F_{\rm PL}$ and $F_{\rm disk}$ are the unabsorbed component fluxes in the 0.5--10~keV band, in units of $10^{-11}\,\mathrm{erg\,s^{-1}\,cm^{-2}}$. The reported uncertainties correspond to 90\% credible intervals, while 90\% posterior upper limits are provided for poorly constrained parameters.}
    \resizebox{\textwidth}{!}{
    \begin{tabular}{cccccccc@{\hspace{10pt}}cccc}
        \toprule
        & & \multicolumn{6}{c}{Individual fits} & \multicolumn{4}{c}{Joint fits} \\
        \cmidrule(lr){3-8}\cmidrule(lr){9-12}
        Observation & Model & $N_{\rm H}$ & $\Gamma$ & $F_{\rm PL}$ & $kT_{\rm in}$ & $F_{\rm disk}$ & Stat./dof & $\Gamma$ & $F_{\rm PL}$ & $kT_{\rm in}$ & $F_{\rm disk}$ \\
        \midrule
        EP-240906 & P
        & $3.01^{+0.13}_{-0.12}$ & $1.95^{+0.08}_{-0.08}$ & $23.44^{+1.17}_{-1.03}$ & -- & -- & $308.52/279$
        & $1.96^{+0.05}_{-0.05}$ & $23.38^{+0.69}_{-0.64}$ & -- & -- \\
        EP-240906 & PD
        & $3.05^{+0.32}_{-0.20}$ & $1.76^{+0.30}_{-0.44}$ & $20.42^{+3.36}_{-4.93}$ & $\mathrm{unconstrained}$ & $<6.76$ & $297.63/277$
        & $1.43^{+0.22}_{-0.23}$ & $16.46^{+2.45}_{-2.42}$ & $0.63^{+0.09}_{-0.11}$ & $5.69^{+1.88}_{-1.95}$ \\
        \addlinespace[2pt]
        NICER-240907 & P
        & $3.11^{+0.27}_{-0.25}$ & $2.06^{+0.23}_{-0.14}$ & $26.92^{+2.53}_{-2.07}$ & -- & -- & $114.50/118$
        & $2.02^{+0.07}_{-0.07}$ & $26.33^{+0.86}_{-0.85}$ & -- & -- \\
        NICER-240907 & PD
        & $3.14^{+0.26}_{-0.26}$ & $2.08^{+0.16}_{-0.15}$ & $26.92^{+2.70}_{-3.17}$ & $\mathrm{unconstrained}$ & $<2.05$ & $114.33/116$
        & $1.86^{+0.16}_{-0.18}$ & $21.54^{+2.91}_{-3.07}$ & $0.81^{+0.39}_{-0.28}$ & $3.08^{+2.24}_{-1.68}$ \\
        \addlinespace[2pt]
        EP-240907 & P
        & $3.47^{+0.17}_{-0.16}$ & $2.11^{+0.10}_{-0.09}$ & $26.30^{+1.82}_{-1.55}$ & -- & -- & $205.21/202$
        & $1.93^{+0.07}_{-0.07}$ & $22.89^{+0.60}_{-0.60}$ & -- & -- \\
        EP-240907 & PD
        & $3.56^{+0.72}_{-0.24}$ & $2.14^{+1.31}_{-0.44}$ & $26.92^{+19.54}_{-7.68}$ & $\mathrm{unconstrained}$ & $<9.62$ & $196.87/200$
        & $1.67^{+0.16}_{-0.15}$ & $18.81^{+2.37}_{-2.11}$ & $0.61^{+0.17}_{-0.22}$ & $3.09^{+1.61}_{-1.46}$ \\
        \addlinespace[2pt]
        NICER-240908 & P
        & $3.03^{+0.06}_{-0.06}$ & $2.05^{+0.04}_{-0.04}$ & $24.54^{+0.55}_{-0.51}$ & -- & -- & $628.10/617$
        & $2.05^{+0.03}_{-0.03}$ & $24.51^{+0.41}_{-0.37}$ & -- & -- \\
        NICER-240908 & PD
        & $2.92^{+0.15}_{-0.15}$ & $1.71^{+0.21}_{-0.24}$ & $18.62^{+3.43}_{-3.18}$ & $0.64^{+0.11}_{-0.15}$ & $3.98^{+1.93}_{-1.87}$ & $609.71/615$
        & $1.75^{+0.10}_{-0.12}$ & $19.27^{+1.67}_{-1.85}$ & $0.62^{+0.08}_{-0.08}$ & $3.70^{+1.08}_{-0.95}$ \\
        \addlinespace[2pt]
        EP-240908I & P
        & $3.40^{+0.12}_{-0.12}$ & $2.07^{+0.07}_{-0.07}$ & $23.44^{+1.12}_{-1.00}$ & -- & -- & $345.95/291$
        & $1.93^{+0.05}_{-0.05}$ & $20.93^{+0.44}_{-0.43}$ & -- & -- \\
        EP-240908I & PD
        & $3.40^{+0.18}_{-0.13}$ & $2.08^{+0.30}_{-0.10}$ & $23.44^{+1.25}_{-2.06}$ & $\mathrm{unconstrained}$ & $<2.56$ & $343.25/289$
        & $1.75^{+0.12}_{-0.12}$ & $17.14^{+1.97}_{-2.01}$ & $0.80^{+0.20}_{-0.19}$ & $2.51^{+1.44}_{-1.20}$ \\
        \addlinespace[2pt]
        EP-240908II & P
        & $3.42^{+0.15}_{-0.14}$ & $2.11^{+0.09}_{-0.09}$ & $22.91^{+1.41}_{-1.22}$ & -- & -- & $256.92/217$
        & $1.96^{+0.06}_{-0.06}$ & $19.91^{+0.49}_{-0.48}$ & -- & -- \\
        EP-240908II & PD
        & $3.42^{+0.42}_{-0.28}$ & $1.77^{+0.40}_{-0.67}$ & $17.38^{+5.90}_{-6.39}$ & $\mathrm{unconstrained}$ & $<8.27$ & $244.49/215$
        & $1.38^{+0.20}_{-0.25}$ & $13.11^{+1.81}_{-1.87}$ & $0.69^{+0.09}_{-0.09}$ & $5.47^{+1.60}_{-1.37}$ \\
        \addlinespace[2pt]
        NICER-240909 & P
        & $3.12^{+0.11}_{-0.11}$ & $2.14^{+0.07}_{-0.07}$ & $23.99^{+1.02}_{-0.91}$ & -- & -- & $443.03/445$
        & $2.09^{+0.04}_{-0.04}$ & $23.41^{+0.46}_{-0.47}$ & -- & -- \\
        NICER-240909 & PD
        & $3.11^{+0.16}_{-0.16}$ & $2.13^{+0.21}_{-0.38}$ & $23.99^{+1.21}_{-6.41}$ & $\mathrm{unconstrained}$ & $<4.05$ & $436.11/443$
        & $1.71^{+0.20}_{-0.17}$ & $17.19^{+2.59}_{-2.60}$ & $0.63^{+0.07}_{-0.08}$ & $4.42^{+1.81}_{-1.86}$ \\
        \addlinespace[2pt]
        EP-240909I & P
        & $3.29^{+0.18}_{-0.17}$ & $2.11^{+0.11}_{-0.10}$ & $20.42^{+1.58}_{-1.32}$ & -- & -- & $155.21/159$
        & $2.02^{+0.07}_{-0.07}$ & $18.57^{+0.53}_{-0.53}$ & -- & -- \\
        EP-240909I & PD
        & $3.29^{+0.23}_{-0.30}$ & $2.12^{+0.29}_{-0.75}$ & $19.95^{+1.82}_{-9.74}$ & $\mathrm{unconstrained}$ & $<4.31$ & $152.61/157$
        & $1.78^{+0.18}_{-0.24}$ & $14.60^{+2.03}_{-3.23}$ & $0.74^{+0.22}_{-0.18}$ & $2.65^{+2.38}_{-1.33}$ \\
        \addlinespace[2pt]
        EP-240909II & P
        & $3.53^{+0.21}_{-0.19}$ & $2.17^{+0.12}_{-0.12}$ & $19.95^{+1.86}_{-1.51}$ & -- & -- & $161.22/136$
        & $2.04^{+0.08}_{-0.08}$ & $16.97^{+0.53}_{-0.51}$ & -- & -- \\
        EP-240909II & PD
        & $3.57^{+0.70}_{-0.31}$ & $2.17^{+1.19}_{-0.86}$ & $19.95^{+13.24}_{-9.81}$ & $\mathrm{unconstrained}$ & $<7.01$ & $151.91/134$
        & $1.65^{+0.24}_{-0.23}$ & $12.52^{+2.19}_{-1.95}$ & $0.62^{+0.14}_{-0.16}$ & $3.29^{+1.63}_{-1.45}$ \\
        \addlinespace[2pt]
        EP-240910I & P
        & $3.29^{+0.14}_{-0.14}$ & $2.13^{+0.09}_{-0.08}$ & $16.98^{+1.05}_{-0.91}$ & -- & -- & $273.19/230$
        & $2.03^{+0.06}_{-0.06}$ & $15.65^{+0.41}_{-0.41}$ & -- & -- \\
        EP-240910I & PD
        & $3.27^{+0.16}_{-0.37}$ & $2.11^{+0.11}_{-0.77}$ & $16.98^{+1.19}_{-8.59}$ & $\mathrm{unconstrained}$ & $<4.06$ & $267.11/228$
        & $1.48^{+0.23}_{-0.23}$ & $9.22^{+1.53}_{-1.39}$ & $0.77^{+0.08}_{-0.07}$ & $4.71^{+1.16}_{-1.23}$ \\
        \addlinespace[2pt]
        EP-240910II & P
        & $3.28^{+0.35}_{-0.33}$ & $2.16^{+0.21}_{-0.20}$ & $15.14^{+2.49}_{-1.76}$ & -- & -- & $73.64/68$
        & $2.08^{+0.11}_{-0.10}$ & $13.73^{+0.60}_{-0.59}$ & -- & -- \\
        EP-240910II & PD
        & $3.30^{+0.57}_{-0.43}$ & $2.17^{+0.88}_{-0.87}$ & $14.79^{+5.12}_{-6.77}$ & $\mathrm{unconstrained}$ & $<4.70$ & $69.26/66$
        & $1.31^{+0.43}_{-0.55}$ & $7.92^{+2.17}_{-1.78}$ & $0.68^{+0.14}_{-0.18}$ & $4.58^{+1.75}_{-1.58}$ \\
        \addlinespace[2pt]
        EP-240911I & P
        & $3.43^{+0.16}_{-0.15}$ & $2.23^{+0.10}_{-0.10}$ & $15.14^{+1.15}_{-0.97}$ & -- & -- & $210.11/196$
        & $2.06^{+0.07}_{-0.07}$ & $13.03^{+0.36}_{-0.36}$ & -- & -- \\
        EP-240911I & PD
        & $3.48^{+0.32}_{-0.27}$ & $1.80^{+0.30}_{-0.35}$ & $10.72^{+2.96}_{-2.53}$ & $0.50^{+0.14}_{-0.13}$ & $3.98^{+1.80}_{-2.10}$ & $195.48/194$
        & $1.66^{+0.18}_{-0.22}$ & $9.57^{+1.44}_{-1.42}$ & $0.56^{+0.12}_{-0.13}$ & $2.61^{+1.08}_{-0.80}$ \\
        \addlinespace[2pt]
        EP-240911II & P
        & $3.29^{+0.31}_{-0.28}$ & $2.14^{+0.21}_{-0.19}$ & $13.80^{+2.05}_{-1.46}$ & -- & -- & $52.88/61$
        & $2.10^{+0.12}_{-0.12}$ & $12.61^{+0.63}_{-0.55}$ & -- & -- \\
        EP-240911II & PD
        & $3.44^{+1.19}_{-0.40}$ & $2.21^{+2.15}_{-0.95}$ & $14.13^{+44.35}_{-5.96}$ & $\mathrm{unconstrained}$ & $<6.64$ & $46.32/59$
        & $1.65^{+0.33}_{-0.45}$ & $9.91^{+1.71}_{-2.05}$ & $0.36^{+0.19}_{-0.15}$ & $3.28^{+1.89}_{-1.34}$ \\
        \addlinespace[2pt]
        NICER-240912 & P
        & $3.09^{+0.64}_{-0.57}$ & $2.25^{+0.43}_{-0.38}$ & $11.48^{+4.22}_{-2.06}$ & -- & -- & $37.41/34$
        & $2.21^{+0.19}_{-0.17}$ & $11.10^{+0.91}_{-0.81}$ & -- & -- \\
        NICER-240912 & PD
        & $3.06^{+0.81}_{-0.89}$ & $2.32^{+3.02}_{-0.57}$ & $10.96^{+7.02}_{-10.96}$ & $\mathrm{unconstrained}$ & $<5.89$ & $36.91/32$
        & $1.99^{+0.32}_{-0.45}$ & $9.48^{+1.77}_{-2.25}$ & $0.59^{+0.44}_{-0.33}$ & $<2.74$ \\
        \addlinespace[2pt]
        EP-240912 & P
        & $3.23^{+0.14}_{-0.13}$ & $2.17^{+0.09}_{-0.09}$ & $12.30^{+0.77}_{-0.67}$ & -- & -- & $221.81/226$
        & $2.11^{+0.06}_{-0.06}$ & $11.44^{+0.31}_{-0.29}$ & -- & -- \\
        EP-240912 & PD
        & $3.26^{+0.53}_{-0.21}$ & $2.17^{+0.96}_{-0.55}$ & $12.30^{+4.56}_{-4.54}$ & $\mathrm{unconstrained}$ & $<3.56$ & $212.36/224$
        & $1.74^{+0.17}_{-0.21}$ & $8.31^{+1.14}_{-1.30}$ & $0.62^{+0.09}_{-0.10}$ & $2.19^{+0.98}_{-0.85}$ \\
        \addlinespace[2pt]
        EP-240913I & P
        & $3.19^{+0.18}_{-0.17}$ & $2.27^{+0.12}_{-0.12}$ & $10.00^{+0.94}_{-0.77}$ & -- & -- & $141.67/140$
        & $2.22^{+0.07}_{-0.07}$ & $8.41^{+0.30}_{-0.28}$ & -- & -- \\
        EP-240913I & PD
        & $3.23^{+0.58}_{-0.22}$ & $2.30^{+1.03}_{-0.22}$ & $10.00^{+5.48}_{-1.67}$ & $\mathrm{unconstrained}$ & $<2.39$ & $135.84/138$
        & $1.83^{+0.20}_{-0.21}$ & $6.06^{+1.12}_{-0.91}$ & $0.52^{+0.14}_{-0.14}$ & $1.67^{+0.75}_{-0.61}$ \\
        \addlinespace[2pt]
        EP-240913II & P
        & $3.14^{+0.19}_{-0.18}$ & $2.15^{+0.12}_{-0.12}$ & $7.94^{+0.71}_{-0.57}$ & -- & -- & $156.70/129$
        & $2.11^{+0.07}_{-0.07}$ & $7.51^{+0.25}_{-0.22}$ & -- & -- \\
        EP-240913II & PD
        & $3.18^{+0.66}_{-0.23}$ & $2.17^{+1.18}_{-0.34}$ & $7.94^{+4.47}_{-1.83}$ & $\mathrm{unconstrained}$ & $<2.49$ & $151.24/127$
        & $1.63^{+0.25}_{-0.27}$ & $5.02^{+1.07}_{-0.88}$ & $0.63^{+0.12}_{-0.16}$ & $1.80^{+0.76}_{-0.70}$ \\
        \addlinespace[2pt]
        EP-240914 & P
        & $2.87^{+0.21}_{-0.20}$ & $2.02^{+0.14}_{-0.13}$ & $5.01^{+0.44}_{-0.35}$ & -- & -- & $96.38/104$
        & $2.14^{+0.10}_{-0.09}$ & $5.71^{+0.22}_{-0.20}$ & -- & -- \\
        EP-240914 & PD
        & $2.90^{+0.69}_{-0.27}$ & $2.02^{+1.30}_{-0.87}$ & $5.01^{+2.61}_{-2.16}$ & $\mathrm{unconstrained}$ & $<2.13$ & $87.54/102$
        & $1.48^{+0.34}_{-0.34}$ & $3.65^{+0.74}_{-0.70}$ & $0.56^{+0.11}_{-0.15}$ & $1.69^{+0.59}_{-0.54}$ \\
        \addlinespace[2pt]
        EP-240915 & P
        & $2.97^{+0.31}_{-0.28}$ & $2.15^{+0.22}_{-0.20}$ & $3.98^{+0.62}_{-0.44}$ & -- & -- & $58.62/51$
        & $2.25^{+0.17}_{-0.17}$ & $3.87^{+0.24}_{-0.22}$ & -- & -- \\
        EP-240915 & PD
        & $3.58^{+1.10}_{-0.82}$ & $3.17^{+1.76}_{-1.78}$ & $5.01^{+26.32}_{-2.66}$ & $\mathrm{unconstrained}$ & $<1.96$ & $50.13/49$
        & $1.59^{+0.37}_{-0.55}$ & $2.63^{+0.52}_{-0.53}$ & $0.37^{+0.18}_{-0.11}$ & $1.33^{+0.52}_{-0.45}$ \\
        \addlinespace[2pt]
        EP-240917 & P
        & $2.67^{+0.56}_{-0.46}$ & $2.12^{+0.44}_{-0.39}$ & $1.58^{+0.51}_{-0.25}$ & -- & -- & $10.94/18$
        & $2.31^{+0.28}_{-0.26}$ & $2.00^{+0.21}_{-0.18}$ & -- & -- \\
        EP-240917 & PD
        & $2.83^{+1.65}_{-0.58}$ & $2.26^{+3.00}_{-0.65}$ & $2.00^{+18.90}_{-0.60}$ & $\mathrm{unconstrained}$ & $<1.01$ & $5.34/16$
        & $<1.22$ & $1.14^{+0.32}_{-0.33}$ & $0.53^{+0.15}_{-0.17}$ & $1.06^{+0.16}_{-0.16}$ \\
        \bottomrule
    \end{tabular}
    }
    \label{tab:powerlaw_and_diskbb_spectral_fits}
    \label{tab:joint_fit_results}
    \label{tab:comparison_spectral_fits}
\end{table*}

\section{Derivation of the finite re-condensed disc mapping}
\label{app:cnd_derivation}

\subsection{Angular momentum conservation and radial dissipation}

We consider a geometrically thin, Keplerian inner disc extending from
$R_{\rm ISCO}$ to $R_{\rm cnd}$ (Fig.~\ref{fig:recnd_geometry}). The inward accretion rate is allowed to
vary with radius because mass is continuously supplied by condensation
from the surrounding hot flow. We write
\begin{equation}
    \dot M_{\rm d}(R)
    =
    \dot M_{\rm in}m(R),
\end{equation}
with
\begin{equation}
    m(R_{\rm ISCO})=1,
    \qquad
    m(R_{\rm cnd})=0
\end{equation}
Here, $m(R_{\rm ISCO})=1$ follows from the normalisation
$\dot M_{\rm d}(R_{\rm ISCO})=\dot M_{\rm in}$, while
\(m(R_{\rm cnd})=0\) is adopted as the outer boundary condition of the finite re-condensed inner disc, assuming that no radial mass inflow is supplied through the cool phase from larger radii. The inward disc accretion rate is then built up progressively by condensation from the surrounding hot flow for \(R<R_{\rm cnd}\).

Following the re-condensation picture in which hot coronal/ADAF
material condenses onto and sustains an inner cool disc
\citep{meyer2007,liu2007}, we consider a steady Keplerian disc
whose accretion rate varies with radius owing to this mass exchange.
We assume that the condensing material joins the disc with the local
Keplerian specific angular momentum.

Let $\mathcal{T}(R)$ denote the viscous torque and
\begin{equation}
    l(R)=(GMR)^{1/2}
\end{equation}
the Keplerian specific angular momentum. The steady-state angular
momentum conservation equation for a disc with mass loading can then
be written as \citep[e.g.][]{pringle1981, nixon2021}
\begin{equation}
    \frac{{\rm d}}{{\rm d}R}
    \left[
    \dot M_{\rm d}l-\mathcal{T}
    \right]
    =
    l\frac{{\rm d}\dot M_{\rm d}}{{\rm d}R}.
\end{equation}
The terms proportional to ${\rm d}\dot M_{\rm d}/{\rm d}R$ cancel,
leaving
\begin{equation}
    \frac{{\rm d}\mathcal{T}}{{\rm d}R}
    =
    \dot M_{\rm d}\frac{{\rm d}l}{{\rm d}R}.
\end{equation}

Imposing the zero-torque condition
$\mathcal{T}(R_{\rm ISCO})=0$, we obtain
\begin{equation}
    \mathcal{T}(R)
    =
    \int_{R_{\rm ISCO}}^R
    \dot M_{\rm d}(R')
    \frac{{\rm d}l}{{\rm d}R'}
    \,{\rm d}R'.
\end{equation}
For Keplerian rotation,
\begin{equation}
    \frac{{\rm d}l}{{\rm d}R}
    =
    \frac{1}{2}(GM)^{1/2}R^{-1/2}.
\end{equation}

The radiative flux from one face of the disc is related to the viscous
torque through
\begin{equation}
    F_{\rm visc}(R)
    =
    \frac{\mathcal{T}(R)}{4\pi R}
    \left(-\frac{{\rm d}\Omega}{{\rm d}R}\right),
\end{equation}
where
\begin{equation}
    \Omega=(GM/R^3)^{1/2}.
\end{equation}
Using
\begin{equation}
    -\frac{{\rm d}\Omega}{{\rm d}R}
    =
    \frac{3}{2}(GM)^{1/2}R^{-5/2},
\end{equation}
and defining
\begin{equation}
    x=\frac{R}{R_{\rm ISCO}},
\end{equation}
we obtain
\begin{equation}
    F_{\rm visc}(x)
    =
    \frac{3GM\dot M_{\rm in}}
         {8\pi R_{\rm ISCO}^{3}}
    \Phi(x),
    \label{eq:app_Fvisc}
\end{equation}
with
\begin{equation}
    \Phi(x)
    =
    \frac{1}{2}x^{-7/2}
    \int_1^x
    m(y)y^{-1/2}\,{\rm d}y.
    \label{eq:app_Phi}
\end{equation}

\subsection{Mapping onto the \texttt{diskbb} parameters}

Assuming local thermal emission,
\begin{equation}
    F_{\rm visc}(x)=\sigma \left[T_{\rm eff}(x)\right]^{4},
\end{equation}
the maximum effective temperature is
\begin{equation}
    T_{\max}
    =
    \left(
    \frac{3GM\dot M_{\rm in}}
         {8\pi\sigma R_{\rm ISCO}^{3}}
    \right)^{1/4}
    \Phi_{\max}^{1/4},
\end{equation}
where
\begin{equation}
    \Phi_{\max}
    =
    \max_{1<x<X}\Phi(x).
\end{equation}

For an observer at inclination $i$, the bolometric flux from the visible
disc surface is
\begin{equation}
    F_{\rm bol}^{\rm cnd}
    =
    \frac{2\sigma\cos i}{D^2}
    \int_{R_{\rm ISCO}}^{R_{\rm cnd}}
    R T_{\rm eff}^{4}(R)\,{\rm d}R.
\end{equation}
Using Eq.~\ref{eq:app_Fvisc}, this becomes
\begin{equation}
    F_{\rm bol}^{\rm cnd}
    =
    \frac{2\sigma R_{\rm ISCO}^{2}\cos i}{D^2}
    T_{\max}^{4}
    C(X),
\end{equation}
where
\begin{equation}
    C(X)
    =
    \frac{1}{\Phi_{\max}}
    \int_1^X x\Phi(x)\,{\rm d}x.
\end{equation}

For \texttt{diskbb}, the corresponding bolometric flux can be written as \citep{mitsuda1984,makishima1986}
\begin{equation}
    F_{\rm bol}^{\rm diskbb}
    =
    \frac{2\sigma R_{\rm in,app}^{2}\cos i}{D^2}
    \left(T_{\rm in}^{\rm fit}\right)^4.
\end{equation}

We treat \texttt{diskbb} only as an equivalent phenomenological
description of the re-condensed thermal spectrum, which is
\begin{equation}
    F_{\rm bol}^{\rm cnd}=F_{\rm bol}^{\rm diskbb}.
    \label{eq:Fcnd=Fdiskbb}
\end{equation}
Matching the
characteristic colour temperature
\begin{equation}
    T_{\rm in}^{\rm fit}
    =
    f_{\rm col}T_{\max},
\end{equation}
and Eq.~\ref{eq:Fcnd=Fdiskbb} gives
\begin{equation}
    R_{\rm ISCO}
    =
    \xi_{\rm cnd}(X)
    f_{\rm col}^{2}
    R_{\rm in,app},
\end{equation}
where
\begin{equation}
    \xi_{\rm cnd}(X)
    =
    C(X)^{-1/2}
    =
    \left[
    \frac{\Phi_{\max}}
    {\displaystyle\int_1^Xx\Phi(x)\,{\rm d}x}
    \right]^{1/2}.
    \label{eq:app_xicnd}
\end{equation}

\subsection{A simplified condensation prescription and the standard-disc limit}

The detailed radial profile of the condensation rate should in principle
be determined from a self-consistent disc--corona calculation. Since the
present data do not constrain this profile, we adopt a simple linear
prescription for the radial dependence of the disc accretion rate,
\begin{equation}
    m(x)=\frac{X-x}{X-1},
    \label{eq:app_linear_m}
\end{equation}
where \(X=R_{\rm cnd}/R_{\rm ISCO}\).
This prescription satisfies the boundary conditions
\begin{equation}
    m(1)=1,
    \qquad
    m(X)=0
\end{equation}
corresponding to an accretion rate of \(\dot M_{\rm in}\) at the ISCO
and zero cold-disc accretion rate at the outer condensation radius.
The resulting constraints are therefore conditional on this simplified
prescription.

For the adopted linear profile, Eq.~\ref{eq:app_Phi} can be evaluated
explicitly:
\begin{equation}
    \Phi(x)
    =
    \frac{x^{-7/2}}{X-1}
    \left[
    X(\sqrt{x}-1)
    -
    \frac{1}{3}(x^{3/2}-1)
    \right].
    \label{eq:app_Phi_linear}
\end{equation}
For any fixed \(x\), taking the limit \(X\rightarrow\infty\) of Eq.~\ref{eq:app_Phi_linear} gives
\begin{equation}
    \lim_{X\rightarrow\infty}\Phi(x)
    =
    x^{-3}\left(1-x^{-1/2}\right),
\end{equation}
which is the standard Newtonian zero-torque thin-disc profile.

\begin{figure}
    \centering
    \includegraphics[width=0.98\columnwidth]{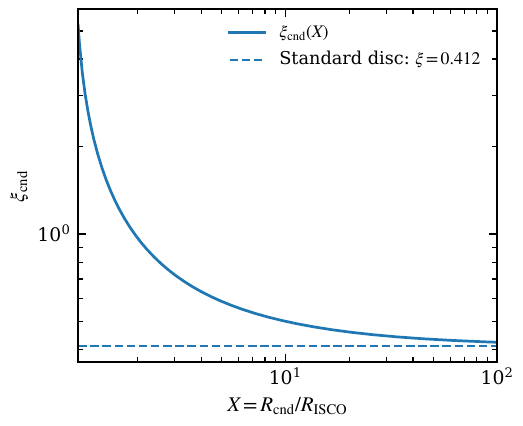}
    \caption{Finite re-condensation disc correction factor $\xi_{\rm cnd}$ as a function of $X=R_{\rm cnd}/R_{\rm ISCO}$ for the linear profile $m(x)=(X-x)/(X-1)$. The dashed line marks the standard thin disc limit, $\xi_{\rm cnd}\simeq0.412$.}
    \label{fig:xi_X}
\end{figure}

Correspondingly,
\begin{equation}
    \lim_{X\to\infty}\xi_{\rm cnd}
    =
    0.412
\end{equation}
as $X\rightarrow\infty$, recovering the usual correction between the
apparent \texttt{diskbb} radius and the physical inner radius.
Figure~\ref{fig:xi_X} illustrates this limiting behaviour.

\bsp	
\label{lastpage}
\end{document}